\documentclass[11pt,a4paper]{article}
\usepackage{jheppub}
\usepackage[T1]{fontenc}
\usepackage{lmodern}
\usepackage{amsmath,amssymb,booktabs,multirow}
\usepackage{tikz}
\usetikzlibrary{decorations.pathmorphing,decorations.markings}
\allowdisplaybreaks

\def\CF{\mathrm{C_F}}
\def\CFsq{\mathrm{C_F^2}}
\def\CFcub{\mathrm{C_F^3}}
\def\CA{\mathrm{C_A}}
\def\CAsq{\mathrm{C_A^2}}
\def\CAcub{\mathrm{C_A^3}}
\def\CAfour{\mathrm{C_A^4}}
\def\CAfive{\mathrm{C_A^5}}
\def\Nc{N_c}

\def\cA{\mathcal{A}}  \def\cAb{\bar{\mathcal{A}}}
\def\bA{\mathbf{A}}   
\def\fA{\mathfrak{A}} \def\fAb{\bar{\mathfrak{A}}}
\def\fAt{\widetilde{\mathfrak{A}}} \def\fAtb{\bar{\widetilde{\mathfrak{A}}}}
\def\bbA{\mathbb{A}}  \def\bbAb{\bar{\mathbb{A}}}
\def\cB{\mathcal{B}}  \def\cBb{\bar{\mathcal{B}}}
\def\fB{\mathfrak{B}} \def\fBb{\bar{\mathfrak{B}}}
\def\cC{\mathcal{C}}  \def\cCb{\bar{\mathcal{C}}}
\def\cD{\mathcal{D}}  \def\cDb{\bar{\mathcal{D}}}
\def\sA{\mathsf{A}} \def\sB{\mathsf{B}} \def\sC{\mathsf{C}} \def\sD{\mathsf{D}} \def\sE{\mathsf{E}}
\def\cN{\mathcal{N}}
\def\cM{\mathcal{M}}
\def\cG{\mathcal{G}}
\def\cX{\mathcal{X}}
\def\cS{\mathcal{S}}
\def\cW{\mathcal{W}}
\def\oW{\overline{\mathcal{W}}}

\def\cWI{\overline{\mathcal{W}}}
\def\cWIR{\widetilde{\overline{\mathcal{W}}}}
\def\cWII{\overline{\overline{\mathcal{W}}}}
\def\cWR{\widetilde{\mathcal{W}}}
\def\cU{\mathcal{U}}
\def\inn{\mathrm{in}}
\def\out{\mathrm{out}}
\def\S{\Sigma}
\def\X{{\scriptscriptstyle X}}
\def\x{{\scriptscriptstyle\mathrm{x}}}
\def\R{{\scriptscriptstyle\mathrm{R}}}
\def\V{{\scriptscriptstyle\mathrm{V}}}
\def\U{{\scriptscriptstyle\mathrm{U}}}
\def\T{{\scriptscriptstyle\mathrm{T}}}
\def\NG{\mathrm{NG}}
\def\irr{\mathrm{irr}}
\def\Lb{\bar{L}}
\def\Lh{\widehat{L}}
\def\eps{\epsilon}
\def\sfX{\mathsf{X}}
\def\qb{\bar{q}}

\newcommand{\mr}[1]{\mathrm{#1}}
\renewcommand{\d}{\mathrm{d}}
\newcommand{\as}{\alpha_s}
\newcommand{\asb}{\bar{\alpha}_s}

\newcommand{\wt}[1]{\widetilde{#1}}
\newcommand{\EikAmp}{\texttt{EikAmp}}
\newcommand{\betaFivePlain}{-20.3097(42)}
\newcommand{\aFiveSum}{10.803(56)}
\newcommand{\betaFive}{-19.5864(40)}
\newcommand{\finiteFive}{10.5}
\newcommand{\aSixSum}{44.68(49)}
\newcommand{\bSixSum}{-201.864(68)}
\newcommand{\cSixSum}{4.07000(45)}
\newcommand{\betaSix}{-198.423(67)}
\newcommand{\finiteSix}{25}
\newcommand{\cfFiveA}{20.20}
\newcommand{\cfFiveB}{-19.59}
\newcommand{\cfSixA}{143.96}
\newcommand{\cfSixB}{-202.42}

\newcommand{\SratioTwo}{0.82}
\newcommand{\SratioThree}{0.20}
\newcommand{\SratioFour}{0.16}
\newcommand{\SratioFive}{0.099}
\newcommand{\SratioSix}{0.077}
\newcommand{\ratioFive}{-1.88}
\newcommand{\ratioSix}{-4.54}

\title{\boldmath Non-global logarithms at finite $N_c$ up to six loops}

\author{Kamel Khelifa-Kerfa}

\affiliation{Department of Physics and Materials Sciences, College of Arts and Sciences,\\
Qatar University, P.O. Box 2713, Doha, Qatar}

\emailAdd{kkerfa@qu.edu.qa}

\abstract{We extend our earlier four-loop calculation of non-global logarithms at finite $N_c$ to five and six loops. The observable is the hemisphere mass distribution in $e^+e^-$ annihilation into two jets, treated at leading logarithmic accuracy. As in the four-loop case, the only ingredients are the squared amplitudes for the emission of soft, strongly energy-ordered real and virtual gluons in the eikonal approximation. We find that the non-global logarithms keep exponentiating at five and six loops and that the colour structure of the exponent is the one conjectured in our previous work. Their large-$N_c$ limit reproduces the results known in the literature. The genuine finite-$N_c$ corrections to the coefficients, which amount to $1.5\%$ at four loops, rise to about $10\%$ at five loops and $25\%$ at six loops. We compare the resulting exponential form with the all-orders numerical results available at large and at finite $N_c$, and assess the effect of the finite-$N_c$ corrections on the distribution.}


\begin{document}
\maketitle
\flushbottom

\section{Introduction}
\label{sec:intro}

Jet observables are central to the precision programme of the LHC and of future lepton colliders. Close to the exclusive boundary of their phase space the perturbative expansion of their distributions is spoiled by large logarithms, and reliable predictions require that these logarithms be summed to all orders (see for instance the reviews \cite{Larkoski:2017jix, Kogler:2018hem} and references therein).
For global observables, i.e., those whose value is affected by emissions anywhere in the angular phase space, this resummation is by now a mature subject. It has been automated at next-to-leading logarithmic (NLL) accuracy \cite{Banfi:2004yd} and, for event shapes in $e^+e^-$ annihilation, at NNLL accuracy \cite{Banfi:2014sua}. For a number of specific observables it has moreover been carried out at N$^3$LL accuracy \cite{Becher:2008cf, Chien:2010kc, Abbate:2010xh, Hoang:2014wka, Bizon:2017rah}, and even beyond \cite{Duhr:2022yyp, Camarda:2023dqn, Billis:2024dqq}.
The situation is far less satisfactory for non-global observables \cite{Dasgupta:2001sh, Dasgupta:2002bw}, whose definition involves only a limited angular region of the phase space. In addition to the usual Sudakov (primary) logarithms, their distributions receive a tower of single logarithms, the non-global logarithms (NGLs). These are generated when an arbitrary number of soft, energy-ordered gluons at large angles outside the measured region coherently radiate a yet softer gluon into it. For a long time the only way to resum NGLs was numerical and restricted to the large-$\Nc$ limit, either through a Monte Carlo (MC) algorithm \cite{Dasgupta:2001sh, Dasgupta:2002bw} or through the non-linear Banfi--Marchesini--Smye (BMS) evolution equation \cite{Banfi:2002hw}.

Much progress has been achieved since then. The finite-$\Nc$ generalisation of the BMS equation proposed by Weigert \cite{Weigert:2003mm} was solved numerically by Hatta and Ueda for $e^+e^-$ annihilation \cite{Hatta:2013iba} and for hadronic collisions \cite{Hatta:2020wre}, and was applied to the hemisphere mass distribution by Hagiwara, Hatta and Ueda (HHU) \cite{Hagiwara:2015bia}. A deep connection between NGLs and BFKL dynamics was uncovered in ref.~\cite{Caron-Huot:2015bja}, factorisation theorems for non-global observables were established \cite{Larkoski:2015zka, Becher:2016mmh}, the resummation of NGLs was extended to next-to-leading logarithmic accuracy at large $\Nc$ \cite{Banfi:2021owj, Banfi:2021xzn, Becher:2023vrh}, and parton-shower algorithms that go beyond the leading-colour approximation were developed \cite{Platzer:2013fha, Forshaw:2019ver, DeAngelis:2020rvq, Forshaw:2025bmo}. On the fixed-order side, Schwartz and Zhu (SZ) solved the BMS equation iteratively up to five loops \cite{Schwartz:2014wha}, and their solution was extended up to twelve loops by Caron-Huot \cite{12loop} (see also ref.~\cite{Larkoski:2016zzc}, where the analytic structure of the NGLs series at large $\Nc$ was investigated).

At finite $\Nc$, NGLs were first computed analytically at fixed order beyond two loops in our previous work \cite{Khelifa-Kerfa:2015mma}, where the coefficients for the hemisphere mass distribution in $e^+e^-$ annihilation into two jets were obtained completely up to four loops and only in part at five loops. That calculation needed nothing but the eikonal squared-amplitudes for soft, energy-ordered real and virtual gluons \cite{Delenda:2015tbo}, integrated over the phase space left uncancelled by the measurement. The same method has since been applied to other processes and observables, such as vector/Higgs boson production in association with a jet at hadron colliders \cite{Khelifa-Kerfa:2020nlc, Khelifa-Kerfa:2024udm} and hemisphere, dijet and jet mass distributions defined with various jet algorithms \cite{Khelifa-Kerfa:2024hwx, Khelifa-Kerfa:2025cdn, Khelifa-Kerfa:2025jev, Khelifa-Kerfa:2025jzl}. In all of these works NGLs were computed up to four loops at most. Two obstacles stand in the way of going further. The first concerns the squared amplitudes. The number of terms that they contain grows factorially with the loop order, and from four loops onwards their simple structure is lost because of the genuine finite-$\Nc$ ``monster'' contributions~\cite{Dokshitzer:1991wu, Delenda:2015tbo}. At five loops these terms could not be written in a compact analytical form \cite{Delenda:2015tbo}, let alone be integrated \cite{Khelifa-Kerfa:2015mma}. The second obstacle is the phase space, where its dimension grows with the loop order, and the integrals become hard to evaluate even numerically.

The present paper removes both obstacles and carries the calculation of ref.~\cite{Khelifa-Kerfa:2015mma} through to six loops, with the method itself left unchanged. The squared amplitudes are supplied by a new version of the \EikAmp\ program \cite{EikAmp}, which handles every real/virtual configuration of the gluons at finite $\Nc$ and, in principle, at any loop order. A by-product of the latter work is the observation that the squared amplitudes are naturally written in terms of a single function, the $X$-channel function, which generalises the $t$- and $u$-channel functions that we identified at four loops in ref.~\cite{Delenda:2015tbo}. We show herein that the monster terms take a remarkably simple form in terms of this function. As for the phase space, we split the irreducible contribution at each order into a sum of separately finite terms. In each of them the directions of the gluons inside the measured hemisphere are integrated analytically, and the remaining integrations, over the gluons outside it, are carried out analytically where possible and numerically otherwise.

Our results show that the exponentiation of NGLs, established up to four loops, continues to hold at five and six loops, and they fix the corresponding coefficients of the exponent of the non-global factor. The colour structure of these coefficients is precisely that of the all-orders ansatz put forth in ref.~\cite{Khelifa-Kerfa:2015mma}, although the numerical values of the finite-$\Nc$ coefficients turn out to be quite different from the educated guess made therein. In particular, the genuine finite-$\Nc$ correction to the NGLs coefficient, which is about $1.5\%$ of the large-$\Nc$ result at four loops, increases to about $10\%$ at five loops and $25\%$ at six loops. As a check, the large-$\Nc$ limit of our coefficients is compared with the results of SZ \cite{Schwartz:2014wha} and Caron-Huot \cite{12loop}, and the two agree up to six loops. The exponential form is then confronted with the all-orders numerical results at large $\Nc$ \cite{Dasgupta:2001sh} and, which was not possible in our previous work, at finite $\Nc$ \cite{Hagiwara:2015bia}, and the consequences for phenomenology are discussed.
We also show that a simple Pad\'e resummation of the exponent considerably extends the range of the logarithm over which our result agrees with the all-orders ones.

The paper is structured as follows. Section~\ref{sec:EikAmp} is devoted to the eikonal squared-amplitudes at five and six loops, which are written in terms of the antenna functions and the $X$-channel function. The lengthy finite-$\Nc$ contributions are given explicitly in the \texttt{Mathematica} notebooks that accompany this paper. Section~\ref{sec:NGLs} recalls the observable and the way in which NGLs are extracted, and contains the five- and six-loop calculations, a summary of the general properties of the finite parts, and the resulting exponential form. Section~\ref{sec:Comparison} compares our results with the large-$\Nc$ ones of refs.~\cite{Schwartz:2014wha, 12loop} and with the all-orders results of refs.~\cite{Dasgupta:2001sh, Hagiwara:2015bia}, and quantifies the finite-$\Nc$ corrections. Our conclusions are drawn in section~\ref{sec:Conclusions}.

\section{Eikonal amplitudes squared}
\label{sec:EikAmp}

We consider the process $e^+e^-\to q(p_a)\,\qb(p_b)+g_1(k_1)+\cdots+g_m(k_m)$, where the $m$ soft gluons are strongly ordered in energy, $Q\gg\omega_1\gg\omega_2\gg\cdots\gg\omega_m$, with $Q$ the hard scale. The eikonal amplitude squared for a given configuration $X= \mathrm{x_1x_2\cdots x_m}$ of the gluons, with $\mathrm{x_i=R}$ ($\mathrm{x_i=V}$) if gluon $k_i$ is real (virtual), is denoted $\cW^\X_{12\cdots m}$. The general formalism, together with explicit expressions up to five loops, was presented in ref.~\cite{Delenda:2015tbo}. All squared amplitudes used in this paper have been computed with the new version of the \EikAmp\ program \cite{EikAmp}, to which we refer the reader for full details. Here we restrict ourselves to the features and formulae that the calculation of NGLs requires. Two general properties of the eikonal approximation will be used repeatedly \cite{Delenda:2015tbo}. Firstly, turning the softest gluon from real to virtual merely flips the sign of the squared amplitude,
\begin{align}\label{eq:softestV}
 \cW^{\x_1\cdots \x_{m-1}\V}_{12\cdots m} = -\,\cW^{\x_1\cdots \x_{m-1}\R}_{12\cdots m}\,.
\end{align}
Secondly, a virtual gluon never acts as an emitter of softer gluons.

\subsection{Antenna functions and the \texorpdfstring{$X$}{X}-channel function}
\label{sec:Xchannel}

The squared amplitudes are expressed in terms of the following (purely angular) ``antenna'' functions \cite{Khelifa-Kerfa:2015mma, Delenda:2015tbo}:
\begin{subequations}\label{eq:antennae}
\begin{align}
 w^i_{ab} &= k_{ti}^2\,\frac{p_a\cdot p_b}{(p_a\cdot k_i)(k_i\cdot p_b)}\,,\\
 \cA^{ij}_{ab} &= w^i_{ab}\left(w^j_{ai}+w^j_{ib}-w^j_{ab}\right),\\
 \cB^{ijk}_{ab} &= w^i_{ab}\left(\cA^{jk}_{ai}+\cA^{jk}_{ib}-\cA^{jk}_{ab}\right),\\
 \cC^{ijk\ell}_{ab} &= w^i_{ab}\left(\cB^{jk\ell}_{ai}+\cB^{jk\ell}_{ib}-\cB^{jk\ell}_{ab}\right),\\
 \cD^{ijk\ell m}_{ab} &= w^i_{ab}\left(\cC^{jk\ell m}_{ai}+\cC^{jk\ell m}_{ib}-\cC^{jk\ell m}_{ab}\right),
\end{align}
\end{subequations}
where $k_{ti}$ is the transverse momentum of gluon $k_i$ with respect to the $q\qb$ axis. Superscript indices are always different from each other and from the subscript ones, and are ordered according to the energy ordering of the corresponding gluons. Whenever one of the above antennae (or of the pseudo-antennae introduced below) is written with an overhead bar, then we mean the same definition but with the leading factor $w^i_{ab}$ divided out; e.g., $\cAb^{ij}_{ab}=\cA^{ij}_{ab}/w^i_{ab}$ and $\cBb^{ijk}_{ab}=\cB^{ijk}_{ab}/w^i_{ab}$. The normalisation of the squared amplitudes is that of ref.~\cite{Delenda:2015tbo}, i.e., $\cW^\R_1=2\,\CF\,w^1_{ab}$. They differ from those employed in ref.~\cite{Khelifa-Kerfa:2015mma} by a factor $2^m$ at $m$ loops, which will be compensated for by the phase-space factor (see section~\ref{sec:NGLs}).

In ref.~\cite{EikAmp} it is shown that the eikonal squared-amplitudes are naturally written in terms of the $X$-channel function, which is defined for the emission of a gluon $k_n$ off two dipoles $(ij)$ and $(k\ell)$ of harder partons by:
\begin{align}\label{eq:Xchannel}
 \cX^n_{ij,k\ell} = w^n_{i\ell}+w^n_{jk}-w^n_{ik}-w^n_{j\ell}\,,
\end{align}
with $w^n_{ii}=0$. The derivation of this statement rests on the colour structure of the multi-gluon amplitudes and is deferred to ref.~\cite{EikAmp}. For the present paper we only need the definition \eqref{eq:Xchannel} and the properties that follow from it.

The function \eqref{eq:Xchannel} reduces, for special choices of its indices, to all the building blocks of the squared amplitudes of ref.~\cite{Delenda:2015tbo}. For identical dipoles one has the one-loop antenna, $\cX^n_{ij,ij}=2\,w^n_{ij}$, while for two adjacent dipoles one obtains the two-loop antenna, $\cX^n_{ij,jk}=-\cAb^{jn}_{ik}$. In the general case it is simply the difference between two such antennae \cite{Delenda:2015tbo},
\begin{align}\label{eq:XfromA}
 \cX^n_{ij,k\ell} = \cAb^{jn}_{ik}-\cAb^{jn}_{i\ell}\,.
\end{align}
Moreover, the $t$- and $u$-channel functions of ref.~\cite{Delenda:2015tbo} (eq.~(56) therein) are nothing but $T^{k\ell}_{ij}(n)=\cX^n_{i\ell,kj}$ and $U^{k\ell}_{ij}(n)=\cX^n_{ik,\ell j}$. The squared amplitudes that we present in this section only involve the following three such functions for the system formed by the quark, the anti-quark and the two hardest gluons:
\begin{subequations}\label{eq:TUD}
\begin{align}
 T_n &\equiv T^{12}_{ab}(n)=\cX^n_{a2,1b} = w^n_{ab}+w^n_{12}-w^n_{a1}-w^n_{b2}\,,\\
 U_n &\equiv U^{12}_{ab}(n)=\cX^n_{a1,2b} = w^n_{ab}+w^n_{12}-w^n_{a2}-w^n_{b1}\,,\\
 \Delta_n &\equiv T_n-U_n=\cX^n_{ab,12} = w^n_{a2}+w^n_{b1}-w^n_{a1}-w^n_{b2}\,.
\end{align}
\end{subequations}
Therefore all the eikonal squared-amplitudes are built up from the two-loop antenna function $\cAb_{ij}^{k\ell}$, as anticipated in ref.~\cite{Delenda:2015tbo}. Note that $T_n = U_n(a \leftrightarrow b)$ and $\Delta_n = - \Delta_n(a \leftrightarrow b)$, under the interchange of the quark and the anti-quark.

As a first illustration, consider the four-loop finite-$\Nc$ pseudo-antenna $\bA^{1234}_{ab}$ of ref.~\cite{Delenda:2015tbo}, which represents the first genuine finite-$\Nc$ correction to the eikonal squared-amplitudes: $\cWII^{\R\R\R\R}_{1234}=4\,\CF\CAsq\left(\CF-\CA/2\right)\bA^{1234}_{ab}$. Expressed in terms of the functions \eqref{eq:TUD} it assumes the simple form:
\begin{align}\label{eq:boldA}
 \bA^{1234}_{ab} = -\,w^1_{ab}\left[2\,\kappa_{\U}\,U_3\,U_4+2\,\kappa_{\T}\,T_3\,T_4+\cAb^{12}_{ab}\,\Delta_3\,\Delta_4\right],
\end{align}
where we have introduced the short-hand notation
\begin{align}\label{eq:kappa}
 \kappa_{\U}=\frac{1}{2}\left(w^2_{ab}+w^2_{1b}-w^2_{a1}\right),\qquad
 \kappa_{\T}=\frac{1}{2}\left(w^2_{ab}+w^2_{a1}-w^2_{1b}\right).
\end{align}
The pseudo-antenna $\bA^{ijk\ell}_{xy}$ for a general set of indices follows from the above by the replacements $\{a,b,1,2,3,4\}\to\{x,y,i,j,k,\ell\}$.

\subsection{Five loops: recap}
\label{sec:EikAmp_FiveLoops}

The eikonal amplitude squared at five loops was presented in ref.~\cite{Delenda:2015tbo}. It is written in the usual form
\begin{align}\label{eq:W5}
 \cW^{\R\R\R\R\R}_{12345} = \cWR^{\R\R\R\R\R}_{12345}+\cWI^{\R\R\R\R\R}_{12345}\,,
\end{align}
where the reducible part $\cWR$ is the sum of all possible products of the irreducible parts of lower-order squared amplitudes (eq.~(67) of ref.~\cite{Delenda:2015tbo}), and the irreducible part is split into two contributions, $\cWI^{\R\R\R\R\R}_{12345}=\cWIR^{\R\R\R\R\R}_{12345}+\cWII^{\R\R\R\R\R}_{12345}$. The first contribution resembles previous orders and reads:
\begin{align}\label{eq:W5tilde}
 \cWIR^{\R\R\R\R\R}_{12345} &= 2\,\CF\CAfour\Bigg[\cD^{12345}_{ab}+\cA^{12}_{ab}\prod_{i=3}^5\cAb^{1i}_{ab}
 +\sum_{jk\ell m=2}^5\Big(\cA^{1j}_{ab}\cAb^{1k}_{ab}\cBb^{1\ell m}_{ab}\,\Theta^{j<k}+\cA^{1j}_{ab}\cCb^{1k\ell m}_{ab}\,+\notag\\
 &\qquad+\cB^{1jk}_{ab}\cBb^{1\ell m}_{ab}\,\Theta^{j<\ell}+\cA^{1j}_{ab}\fAb^{1k\ell m}_{ab}\,\Theta^{k<\ell<m}\Big)
 +\sum_{k\ell m=3}^5\fAt^{12k\ell m}_{ab}\,\Theta^{\ell<m}\,+\notag\\
 &\qquad+\bbA^{12345}_{ab}+\fB^{12345}_{ab}\Bigg]+\notag\\
 &+4\,\CF\CAcub\left(\CF-\frac{\CA}{2}\right)\sum_{jk\ell m=2}^5\cAb^{1j}_{ab}\,\bA^{1k\ell m}_{ab}\,\Theta^{k<\ell<m}\,,
\end{align}
where $\Theta^{i<j}\equiv\Theta(j-i)$, the indices in each sum may only take different values at once, and the pseudo-antennae are defined by \cite{Delenda:2015tbo}:
\begin{subequations}\label{eq:pseudo5}
\begin{align}
 \fA^{ijk\ell}_{ab} &= w^i_{ab}\left(\cA^{jk}_{ai}\cAb^{j\ell}_{ai}+\cA^{jk}_{ib}\cAb^{j\ell}_{ib}-\cA^{jk}_{ab}\cAb^{j\ell}_{ab}\right),\\
 \fAt^{ijk\ell m}_{ab} &= w^i_{ab}\left(\cA^{jk}_{ai}\cBb^{j\ell m}_{ai}+\cA^{jk}_{ib}\cBb^{j\ell m}_{ib}-\cA^{jk}_{ab}\cBb^{j\ell m}_{ab}\right),\\
 \bbA^{ijk\ell m}_{ab} &= w^i_{ab}\left(\cA^{jk}_{ai}\cAb^{j\ell}_{ai}\cAb^{jm}_{ai}+\cA^{jk}_{ib}\cAb^{j\ell}_{ib}\cAb^{jm}_{ib}-\cA^{jk}_{ab}\cAb^{j\ell}_{ab}\cAb^{jm}_{ab}\right),\\
 \fB^{ijk\ell m}_{ab} &= w^i_{ab}\left(\fA^{jk\ell m}_{ai}+\fA^{jk\ell m}_{ib}-\fA^{jk\ell m}_{ab}\right).
\end{align}
\end{subequations}
The second contribution is the totally irreducible term that represents the new genuine finite-$\Nc$ contribution at five loops:
\begin{align}\label{eq:W5bb}
 \cWII^{\R\R\R\R\R}_{12345} = 4\,\CF\CAcub\left(\CF-\frac{\CA}{2}\right)\cN^{\R\R\R\R\R}_{12345}\,.
\end{align}

The squared amplitudes for the other gluon configurations are deduced from the above as explained in ref.~\cite{Delenda:2015tbo}. For the terms in eq.~\eqref{eq:W5tilde} one sets to zero all (pseudo-)antenna functions for which a virtual gluon plays the role of an emitter, and multiplies the result by a factor $(-1)$ for each virtual gluon. Moreover, the squared amplitudes for the configurations in which gluon $k_2$ is virtual assume the factorised form (eq.~(72a) of ref.~\cite{Delenda:2015tbo}):
\begin{align}\label{eq:RVfact}
 \cW^{\R\V \x_3\cdots \x_m}_{123\cdots m} = \frac{\cW^{\R\V}_{12}}{\cW^{\R}_1}\;\cW^{\R \x_3\cdots \x_m}_{13\cdots m}
 \qquad\Longrightarrow\qquad
 \cWI^{\R\V \x_3\cdots \x_m}_{123\cdots m} = -\,\CA\,\cAb^{12}_{ab}\;\cWI^{\R \x_3\cdots \x_m}_{13\cdots m}\,,
\end{align}
which holds at any loop order $m$, and are thus entirely determined by the lower-order squared amplitudes. The only configurations that contain new totally irreducible finite-$\Nc$ contributions are therefore those in which both gluons $k_1$ and $k_2$ are real, $\cWII^{\R\R \x_3\x_4\R}_{12345}=4\,\CF\CAcub\left(\CF-\CA/2\right)\cN^{\R\R \x_3\x_4\R}_{12345}$. The four corresponding functions satisfy the sum rule \cite{Delenda:2015tbo}:
\begin{align}\label{eq:sumrule5}
 \cN^{\R\R\R\R\R}_{12345}+\cN^{\R\R\R\V\R}_{12345}+\cN^{\R\R\V\R\R}_{12345}+\cN^{\R\R\V\V\R}_{12345}=0\,.
\end{align}

In ref.~\cite{Delenda:2015tbo} it had not been possible to write the functions $\cN^{\R\R \x_3\x_4\R}_{12345}$ in a compact analytical form, due to the breaking of the mirror symmetry, and only their lengthy expansions in terms of the one-loop antennae were provided. It turns out that they are substantially simpler when written in terms of the $X$-channel functions. Consider, for instance, the configuration $X=\mathrm{RRVVR}$, for which the virtual gluons $k_3$ and $k_4$ (as well as the softest gluon $k_5$) are emitted by the ensemble $\{a,b,1,2\}$. Adding up the last line of eq.~\eqref{eq:W5tilde} and eq.~\eqref{eq:W5bb} for this configuration one finds that the complete finite-$\Nc$ part of the irreducible squared amplitude is
\begin{subequations}\label{eq:G5}
\begin{align}
 \cWI^{\R\R\V\V\R}_{12345}\Big|_{\rm f\Nc} &= 4\,\CF\CAcub\left(\CF-\frac{\CA}{2}\right)\cG^{\R\R\V\V\R}_{12345}\,,\qquad
 \cG^{\R\R\V\V\R}_{12345}=\sum_{j=3}^5\cAb^{1j}_{ab}\,\bA^{12k\ell}_{ab}+\cN^{\R\R\V\V\R}_{12345}\,,
\end{align}
where $k<\ell$ are the two indices in $\{3,4,5\}$ other than $j$. This function may be rewritten as
\begin{align}\label{eq:G5-UTD}
	\cG^{\R\R\V\V\R}_{12345} &= -\,w^1_{ab}\Big[\kappa_{\U}\,F_{\U}+\kappa_{\T}\,F_{\T}+\cAb^{12}_{ab}\,F_{\scriptscriptstyle\Delta}\Big]\,,
\end{align}
\end{subequations}
where
\begin{subequations}\label{eq:F5}
\begin{align}
 F_{\U} &= 4\left(P_3\,U_4\,U_5+U_3\,P_4\,U_5+U_3\,U_4\,P_5\right)+\frac{1}{2}\,U_3\left(\Delta_4\,U_5+U_4\,\Delta_5\right),\\
 F_{\T} &= 4\left(P'_3\,T_4\,T_5+T_3\,P'_4\,T_5+T_3\,T_4\,P'_5\right)-\frac{1}{2}\,T_3\left(\Delta_4\,T_5+T_4\,\Delta_5\right),\\
 F_{\scriptscriptstyle\Delta} &= \left(P_3+P'_3\right)\Delta_4\,\Delta_5+\Delta_3\left(P_4+P'_4\right)\Delta_5+\Delta_3\,\Delta_4\left(P_5+P'_5\right)+\notag\\
 &\quad+\frac{1}{2}\,\Delta_3\left[\Delta_4\left(T_5+U_5\right)+\left(T_4+U_4\right)\Delta_5\right],
\end{align}
\end{subequations}
with
\begin{align}\label{eq:PPp}
 P_n=\frac{1}{2}\left(\cAb^{1n}_{ab}+\cAb^{2n}_{1b}\right),\qquad
P'_n=\frac{1}{2}\left(\cAb^{2n}_{ab}+\cAb^{1n}_{2b}\right).
\end{align}
As for $T_n$ and $U_n$ in eqs.~\eqref{eq:TUD}, the function $F_{\T}$ is the mirror image of $F_{\U}$ under the interchange $a\leftrightarrow b$ of the quark and anti-quark. Notice that eq.~\eqref{eq:G5-UTD} has exactly the same structure as the four-loop result \eqref{eq:boldA}.

Out of the remaining three functions only one is new. Indeed, we find that the sum of the squared amplitudes over the real and virtual configurations of the next-to-softest gluon $k_4$ is obtained from the four-loop squared amplitude by simply replacing the one-loop antenna of its softest gluon by the two-loop antenna, $w^4_{ij}\to\CA\,\cA^{45}_{ij}$. For the totally irreducible parts this translates into
\begin{subequations}\label{eq:N5relations}
\begin{align}
 \cN^{\R\R\V\R\R}_{12345}+\cN^{\R\R\V\V\R}_{12345} &= -\,\bA^{123\{45\}}_{ab}\,,\\
 \cN^{\R\R\R\R\R}_{12345}+\cN^{\R\R\R\V\R}_{12345} &= +\,\bA^{123\{45\}}_{ab}\,,
\end{align}
\end{subequations}
where $\bA^{123\{45\}}_{ab}$ stands for the pseudo-antenna \eqref{eq:boldA} with $w^4_{ij}$ replaced by $\cA^{45}_{ij}$, i.e., with
\begin{align}\label{eq:cascadeTU}
 T_4\to\cA^{45}_{ab}+\cA^{45}_{12}-\cA^{45}_{a1}-\cA^{45}_{b2}\,,\qquad
 U_4\to\cA^{45}_{ab}+\cA^{45}_{12}-\cA^{45}_{a2}-\cA^{45}_{b1}\,.
\end{align}
The relations \eqref{eq:N5relations} are consistent with the sum rule \eqref{eq:sumrule5}. The only remaining independent function, $\cN^{\R\R\R\V\R}_{12345}$, for which gluon $k_3$ is a real emitter, is lengthier. The complete finite-$\Nc$ part of the corresponding irreducible squared amplitude, $\cG^{\R\R\R\V\R}_{12345}$, consists of $248$ products of $X$-channel functions (compared to $1460$ products of one-loop antennae). Its full expression, together with those of all other five-loop reducible and irreducible squared amplitudes, is provided in the accompanying \texttt{Mathematica} notebook \texttt{EikAmpSq\_5loops.nb}.

\subsection{Six loops}
\label{sec:EikAmp_SixLoops}

The eikonal amplitude squared at six loops may be written in the usual form:
\begin{align}\label{eq:W6}
 \cW^{\R\R\R\R\R\R}_{123456} = \cWR^{\R\R\R\R\R\R}_{123456}+\cWI^{\R\R\R\R\R\R}_{123456}\,,
\end{align}
where the reducible part reads:
\begin{align}\label{eq:W6red}
 \cWR^{\R\R\R\R\R\R}_{123456} &= \frac{1}{s_6}\sum_{ijk\ell mn=1}^6\left[\cW^\R_i\,\cW^{\R\R\R\R\R}_{jk\ell mn}+\cW^{\R\R}_{ij}\,\cW^{\R\R\R\R}_{k\ell mn}+\cW^{\R\R\R}_{ijk}\,\cW^{\R\R\R}_{\ell mn}\right]\notag\\
 &= \prod_{i=1}^6\cW^\R_i+\sum_{ijk\ell mn=1}^6\Big[\cW^\R_i\cW^\R_j\cW^\R_k\cW^\R_\ell\,\cWI^{\R\R}_{mn}\,\Theta^{i<j<k<\ell}\,+\notag\\
 &\quad+\cW^\R_i\cW^\R_j\cW^\R_k\,\cWI^{\R\R\R}_{\ell mn}\,\Theta^{i<j<k}+\cW^\R_i\cW^\R_j\,\cWI^{\R\R\R\R}_{k\ell mn}\,\Theta^{i<j}\,+\notag\\
 &\quad+\cW^\R_i\cW^\R_j\,\cWI^{\R\R}_{k\ell}\cWI^{\R\R}_{mn}\,\Theta^{i<j,\,k<m}+\cW^\R_i\,\cWI^{\R\R}_{jk}\cWI^{\R\R\R}_{\ell mn}\,+\notag\\
 &\quad+\cW^\R_i\,\cWI^{\R\R\R\R\R}_{jk\ell mn}+\cWI^{\R\R}_{ij}\cWI^{\R\R}_{k\ell}\cWI^{\R\R}_{mn}\,\Theta^{i<k<m}+\cWI^{\R\R}_{ij}\cWI^{\R\R\R\R}_{k\ell mn}\,+\notag\\
 &\quad+\cWI^{\R\R\R}_{ijk}\cWI^{\R\R\R}_{\ell mn}\,\Theta^{i<\ell}\Big]\,.
\end{align}
As usual the coefficient $1/s_6$ is there to cancel out any repeated occurrences of the same contribution, the indices in the sums may only take different values at once, and the indices of each (irreducible) squared amplitude are always in ascending order from left to right. The step functions avoid double counting of the terms. Eq.~\eqref{eq:W6red} contains a total of $202$ terms, which correspond to the possible ways of distributing the six gluons into two or more independent sets.

The irreducible part is, as before, split into two contributions,
\begin{align}\label{eq:W6irr}
 \cWI^{\R\R\R\R\R\R}_{123456} = \cWIR^{\R\R\R\R\R\R}_{123456}+\cWII^{\R\R\R\R\R\R}_{123456}\,.
\end{align}
The first contribution is the generalisation of the large-$\Nc$ terms of eq.~\eqref{eq:W5tilde}. It reads:
\begin{align}\label{eq:W6tilde}
 \cWIR^{\R\R\R\R\R\R}_{123456} &= 2\,\CF\CAfive\Bigg[\sA^{123456}_{ab}+\sB^{123456}_{ab}+\sD^{123456}_{ab}+\sE^{123456}_{ab}+\sum_{k\ell m=4}^6\sC^{123k\ell m}_{ab}\,\Theta^{\ell<m}\,+\notag\\
 &+\sum_{k\ell mn=3}^6\Big(\wt{\sA}^{12k\ell mn}_{ab}\,\Theta^{\ell<m<n}+\wt{\sB}^{12k\ell mn}_{ab}\,\Theta^{\ell<m<n}+\wt{\sC}^{12k\ell mn}_{ab}\,\Theta^{k<\ell,\,m<n}\,+\notag\\
 &\qquad+\wt{\sD}^{12k\ell mn}_{ab}\,\Theta^{k<\ell,\,k<m<n}\Big)+\notag\\
 &+\sum_{jk\ell mn=2}^6\cA^{1j}_{ab}\Big(\cDb^{1k\ell mn}_{ab}+\fBb^{1k\ell mn}_{ab}\,\Theta^{m<n}+\fAtb^{1k\ell mn}_{ab}+\bbAb^{1k\ell mn}_{ab}\,\Theta^{\ell<m<n}\,+\notag\\
 &\qquad+\cAb^{1k}_{ab}\cCb^{1\ell mn}_{ab}\,\Theta^{j<k}+\cAb^{1k}_{ab}\fAb^{1\ell mn}_{ab}\,\Theta^{j<k,\,m<n}+\cAb^{1k}_{ab}\cAb^{1\ell}_{ab}\cBb^{1mn}_{ab}\,\Theta^{j<k<\ell}\,+\notag\\
 &\qquad+\cBb^{1k\ell}_{ab}\cBb^{1mn}_{ab}\,\Theta^{k<m}\Big)+\notag\\
 &+\cA^{12}_{ab}\prod_{j=3}^6\cAb^{1j}_{ab}+\sum_{jk\ell mn=2}^6\cB^{1jk}_{ab}\Big(\cCb^{1\ell mn}_{ab}+\fAb^{1\ell mn}_{ab}\,\Theta^{m<n}\Big)\Bigg]\,,
\end{align}
where the new six-loop pseudo-antennae, for which we use the same (sans-serif) font, are generalisations of those of eqs.~\eqref{eq:pseudo5}:
\begin{subequations}\label{eq:pseudo6a}
\begin{align}
 \sA^{ijk\ell mn}_{ab} &= w^i_{ab}\left(\cD^{jk\ell mn}_{ai}+\cD^{jk\ell mn}_{ib}-\cD^{jk\ell mn}_{ab}\right),\\
 \sB^{ijk\ell mn}_{ab} &= w^i_{ab}\left(\fB^{jk\ell mn}_{ai}+\fB^{jk\ell mn}_{ib}-\fB^{jk\ell mn}_{ab}\right),\\
 \sC^{ijk\ell mn}_{ab} &= w^i_{ab}\left(\fAt^{jk\ell mn}_{ai}+\fAt^{jk\ell mn}_{ib}-\fAt^{jk\ell mn}_{ab}\right),\\
 \sD^{ijk\ell mn}_{ab} &= w^i_{ab}\left(\bbA^{jk\ell mn}_{ai}+\bbA^{jk\ell mn}_{ib}-\bbA^{jk\ell mn}_{ab}\right),\\
 \sE^{ijk\ell mn}_{ab} &= w^i_{ab}\left(\cA^{jk}_{ai}\cAb^{j\ell}_{ai}\cAb^{jm}_{ai}\cAb^{jn}_{ai}+\cA^{jk}_{ib}\cAb^{j\ell}_{ib}\cAb^{jm}_{ib}\cAb^{jn}_{ib}-\cA^{jk}_{ab}\cAb^{j\ell}_{ab}\cAb^{jm}_{ab}\cAb^{jn}_{ab}\right),
\end{align}
\end{subequations}
and
\begin{subequations}\label{eq:pseudo6b}
\begin{align}
 \wt{\sA}^{ijk\ell mn}_{ab} &= w^i_{ab}\left(\cA^{jk}_{ai}\cCb^{j\ell mn}_{ai}+\cA^{jk}_{ib}\cCb^{j\ell mn}_{ib}-\cA^{jk}_{ab}\cCb^{j\ell mn}_{ab}\right),\\
 \wt{\sB}^{ijk\ell mn}_{ab} &= w^i_{ab}\left(\cA^{jk}_{ai}\fAb^{j\ell mn}_{ai}+\cA^{jk}_{ib}\fAb^{j\ell mn}_{ib}-\cA^{jk}_{ab}\fAb^{j\ell mn}_{ab}\right),\\
 \wt{\sC}^{ijk\ell mn}_{ab} &= w^i_{ab}\left(\cA^{jk}_{ai}\cAb^{j\ell}_{ai}\cBb^{jmn}_{ai}+\cA^{jk}_{ib}\cAb^{j\ell}_{ib}\cBb^{jmn}_{ib}-\cA^{jk}_{ab}\cAb^{j\ell}_{ab}\cBb^{jmn}_{ab}\right),\\
 \wt{\sD}^{ijk\ell mn}_{ab} &= w^i_{ab}\left(\cB^{jk\ell}_{ai}\cBb^{jmn}_{ai}+\cB^{jk\ell}_{ib}\cBb^{jmn}_{ib}-\cB^{jk\ell}_{ab}\cBb^{jmn}_{ab}\right).
\end{align}
\end{subequations}
In all (pseudo-)antenna functions an emitting gluon is always harder than the gluons it emits, which restricts the values that the indices may take in the sums of eq.~\eqref{eq:W6tilde}. For instance, in $\fA^{ijk\ell}_{ab}$ one has $i<j$ and $j<k,\ell$, and in $\fAt^{ijk\ell m}_{ab}$ one has $i<j$, $j<k$ and $j<\ell<m$. The bracket in eq.~\eqref{eq:W6tilde} then contains a total of $5!=120$ terms (compared to $4!=24$ terms at five loops, eq.~\eqref{eq:W5tilde}), each of which represents a distinct cascade of emissions in which every gluon is emitted by a harder one. We have verified that it coincides with the large-$\Nc$ part of the output of the \EikAmp\ program and with the formula reported in our previous paper \cite{Benslama:2020wib}.

The second contribution in eq.~\eqref{eq:W6irr} contains all the finite-$\Nc$ corrections at this order:
\begin{align}\label{eq:W6bb}
 \cWII^{\R\R\R\R\R\R}_{123456} = 4\,\CF\CAfour\left(\CF-\frac{\CA}{2}\right)\cN^{\R\R\R\R\R\R}_{123456}+8\,\CF\CAcub\left(\CF-\frac{\CA}{2}\right)^2\cM^{\R\R\R\R\R\R}_{123456}\,.
\end{align}
Unlike at five loops, we do not single out here the finite-$\Nc$ terms that resemble previous orders (the analogue of the last line of eq.~\eqref{eq:W5tilde}), since they play no distinguished role when the squared amplitudes are written in terms of the $X$-channel functions. That is, the function $\cN^{\R\R\R\R\R\R}_{123456}$ is the analogue of the function $\cG$ of eqs.~\eqref{eq:G5}. The novel feature at six loops is the appearance, for the first time, of a second-order finite-$\Nc$ correction with the colour factor $\CF\CAcub\left(\CF-\CA/2\right)^2$. Recall that the first-order one, with the colour factor $\CF\CA^{\!\!\! m-2}\left(\CF-\CA/2\right)$, first appears at four loops \cite{Delenda:2015tbo}. It is thus natural to expect that the $k^{\rm th}$-order finite-$\Nc$ correction, proportional to $\left(\CF-\CA/2\right)^k$, first shows up at $(2k+2)$ loops.

The squared amplitudes for the other gluon configurations are obtained along the same lines as at five loops. For the large-$\Nc$ contribution \eqref{eq:W6tilde} one sets to zero the (pseudo-)antennae for which virtual gluons are emitters and multiplies by $(-1)$ for each virtual gluon. The configurations for which gluon $k_2$ is virtual are given by eq.~\eqref{eq:RVfact} in terms of the five-loop squared amplitudes. The remaining eight configurations, with both gluons $k_1$ and $k_2$ real, involve new functions $\cN^{\R\R \x_3\x_4\x_5\R}_{123456}$ and $\cM^{\R\R \x_3\x_4\x_5\R}_{123456}$, which satisfy the relations (analogous to eqs.~\eqref{eq:N5relations}):
\begin{subequations}\label{eq:N6relations}
\begin{align}
 \cN^{\R\R \x_3\x_4\R\R}_{123456}+\cN^{\R\R \x_3\x_4\V\R}_{123456} &= \cG^{\R\R \x_3\x_4\R}_{1234\{56\}}\,,\\
 \cM^{\R\R \x_3\x_4\R\R}_{123456}+\cM^{\R\R \x_3\x_4\V\R}_{123456} &= 0\,,
\end{align}
\end{subequations}
where the right-hand side of the first relation is the function $\cG^{\R\R \x_3\x_4\R}_{12345}$ with the one-loop antenna $w^5_{ij}$ of its softest gluon replaced by the two-loop antenna $\cA^{56}_{ij}$. Summing over all eight configurations one finds the six-loop analogues of the sum rule \eqref{eq:sumrule5}:
\begin{align}\label{eq:sumrule6}
 \sum_{\x_3\x_4\x_5}\cN^{\R\R \x_3\x_4\x_5\R}_{123456}=0\,,\qquad\qquad \sum_{\x_3\x_4\x_5}\cM^{\R\R \x_3\x_4\x_5\R}_{123456}=0\,.
\end{align}
There are hence four independent functions of each type. The simplest of them are those of the configuration $X=\mathrm{RRVVVR}$. In particular, the second-order finite-$\Nc$ function reads:
\begin{align}\label{eq:M6}
 \cM^{\R\R\V\V\V\R}_{123456} = -\,w^1_{ab}\Big[\kappa_{\U}\,H_{\U}+\kappa_{\T}\,H_{\T}+\cAb^{12}_{ab}\,\Delta_3\,\Delta_4\,\Delta_5\,\Delta_6\Big]\,,
\end{align}
with
\begin{align}\label{eq:H6}
 H_{\U} = U_3\left[U_4\,\Delta_5\,\Delta_6+\frac{1}{2}\,\Delta_4\left(\Delta_5\,U_6+U_5\,\Delta_6\right)\right],
\end{align}
and $H_{\T}$ given by the same expression with $U_n$ replaced by $T_n$. Once again the structure is that of eqs.~\eqref{eq:boldA} and \eqref{eq:G5-UTD}. The other functions are lengthier. The largest of them are those of the all-gluons-real configuration: $\cN^{\R\R\R\R\R\R}_{123456}$ consists of $15883$ products of $X$-channel functions (compared to $35646$ products of one-loop antennae) and $\cM^{\R\R\R\R\R\R}_{123456}$ of $508$ such products (compared to $9209$). The full expressions of all six-loop irreducible squared amplitudes are provided in the accompanying \texttt{Mathematica} notebook \texttt{EikAmpSq\_6loops.nb}.

\section{Non-global logarithms at five and six loops}
\label{sec:NGLs}

\subsection{Hemisphere mass distribution}
\label{sec:Observable}

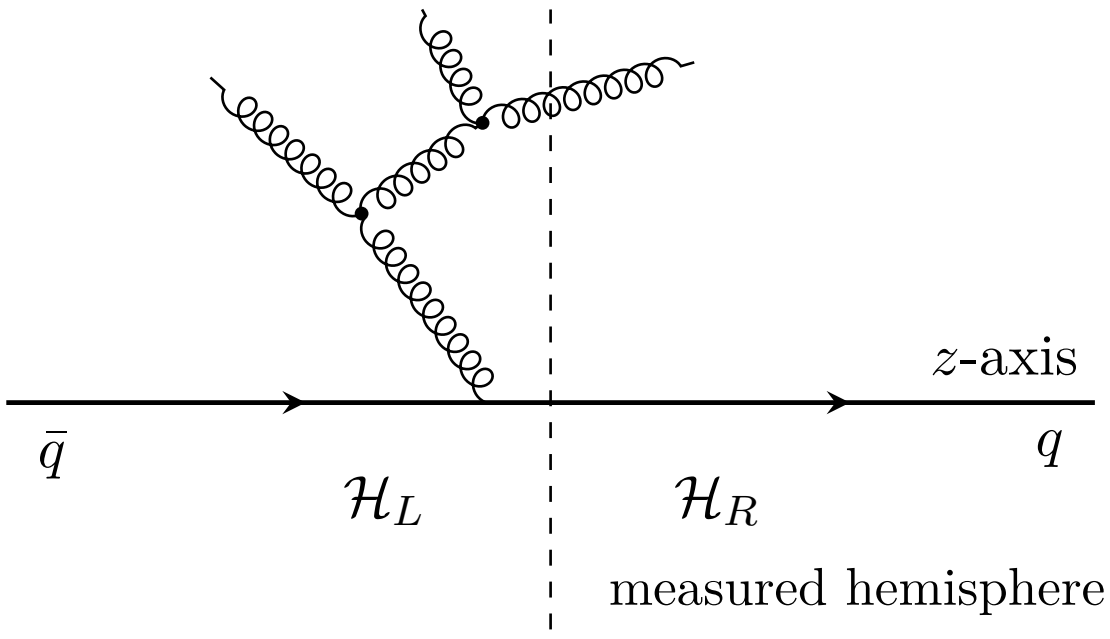
\begin{figure}[t]
\centering
\begin{tikzpicture}[>=stealth,
  gluon/.style={decorate,decoration={coil,aspect=1,segment length=4pt,amplitude=2.4pt},line width=0.5pt},
  quark/.style={line width=0.9pt,postaction={decorate},
                decoration={markings,mark=at position 0.55 with {\arrow{>}}}}]
 \draw[dashed,line width=0.5pt] (0,-1.5) -- (0,2.6);
 \draw[quark] (-3.6,0) -- (0,0);
 \draw[quark] (0,0) -- (3.6,0);
 \node[below] at (-3.3,-0.05) {$\qb$};
 \node[below] at (3.3,-0.05) {$q$};
 \node[above] at (3.0,0.05) {$z$-axis};
 \draw[gluon] (-0.35,0) -- (-1.25,1.25);
 \draw[gluon] (-1.25,1.25) -- (-2.25,2.15);
 \draw[gluon] (-1.25,1.25) -- (-0.45,1.85);
 \draw[gluon] (-0.45,1.85) -- (-0.85,2.6);
 \draw[gluon] (-0.45,1.85) -- (0.95,2.25);
 \fill (-1.25,1.25) circle (1.3pt);
 \fill (-0.45,1.85) circle (1.3pt);
 \node at (-1.1,-0.65) {$\mathcal{H}_L$};
 \node at (1.1,-0.65) {$\mathcal{H}_R$};
 \node[font=\small,anchor=west] at (0.25,-1.25) {measured hemisphere};
\end{tikzpicture}
\caption{The two hemispheres in $e^+e^-\to q\qb$ accompanied by soft gluons. The hemisphere mass is measured in $\mathcal{H}_R$, which contains the quark. Gluons emitted into $\mathcal{H}_L$ are not constrained by the measurement and may radiate softer gluons into $\mathcal{H}_R$.}
\label{fig:hemispheres}
\end{figure}

The observable is the one studied in ref.~\cite{Khelifa-Kerfa:2015mma}, namely the mass of a single hemisphere in $e^+e^-$ annihilation into two jets, and the procedure is identical. Only the definitions and formulae required at five and six loops are therefore repeated here. Further details may be found in that reference. We parametrise the momenta of the final-state partons as
\begin{align}\label{eq:kinematics}
 p_a = \frac{Q}{2}\left(1,0,0,1\right),\qquad p_b = \frac{Q}{2}\left(1,0,0,-1\right),\qquad
 k_i = k_{ti}\left(\cosh\eta_i,\cos\phi_i,\sin\phi_i,\sinh\eta_i\right),
\end{align}
where the rapidity $\eta_i$, the azimuth $\phi_i$ and the transverse momentum $k_{ti}$ of gluon $k_i$ are measured with respect to the $z$-axis, which we take along the direction of the outgoing quark. The plane perpendicular to this axis at the hard vertex divides the event into a right hemisphere, $\mathcal{H}_R$, which contains the quark, and a left hemisphere, $\mathcal{H}_L$, which contains the anti-quark (figure~\ref{fig:hemispheres}). The measurement is performed in $\mathcal{H}_R$ only. Its invariant mass squared, normalised to $Q^2$, is
\begin{align}\label{eq:rho}
\rho= \frac{1}{Q^2} \left(p_a+\sum_{i\in\mathcal{H}_R}k_i\right)^2 \approx\sum_{i\in\mathcal{H}_R}\rho_i\,,
\end{align}
with $\rho_i=x_i\,e^{-\eta_i}$ and $x_i=k_{ti}/Q$.

We consider the integrated distribution, i.e., the fraction of events (relative to the Born cross-section) whose hemisphere mass is smaller than $\rho$, and expand it in the strong coupling:
\begin{align}\label{eq:Sigma_tot}
\S(\rho)=1+\S_1(\rho)+\S_2(\rho)+\cdots\,,
\end{align}
with
\begin{align}\label{eq:Sigma_m}
 \S_m(\rho) = \sum_{\X}\int_{x_1>x_2>\cdots>x_m}\left(\prod_{i=1}^m\d\Phi_i\right)\hat{\cU}_m\,\cW^\X_{12\cdots m}\,,\qquad
 \d\Phi_i = \asb\,\frac{\d x_i}{x_i}\,\d\eta_i\,\frac{\d\phi_i}{4\pi}\,,
\end{align}
where $\asb=\as/\pi$ and $X$ runs over the $2^m$ real/virtual configurations of the gluons. At single-logarithmic accuracy the strong ordering of the gluon energies may equivalently be imposed on their transverse momenta, as done in eq.~\eqref{eq:Sigma_m}. The phase-space factor $\d\Phi_i$ is half that of ref.~\cite{Khelifa-Kerfa:2015mma}; this compensates for the different normalisation of the squared amplitudes noted in section~\ref{sec:Xchannel}. The measurement operator $\hat{\cU}_m$ removes the configurations in which the hemisphere mass exceeds $\rho$. Owing to the strong ordering of the gluon energies it is a product of single-gluon operators, $\hat{\cU}_m=\prod_{i=1}^m\hat{u}_i$, with \cite{Schwartz:2014wha, Khelifa-Kerfa:2015mma}
\begin{align}\label{eq:u_i}
 \hat{u}_i = 1-\Theta^\rho_i\,\Theta^\inn_i\,\hat{\Theta}^\R_i\,,
\end{align}
where $\Theta^\rho_i=\Theta(\rho_i-\rho)$, $\Theta^\inn_i=\Theta(\eta_i)$ and $\Theta^\out_i=\Theta(-\eta_i)$. The step function $\Theta^\inn_i$ ($\Theta^\out_i$) selects gluon $k_i$ when it is emitted inside (outside) the measured hemisphere $\mathcal{H}_R$, and $\hat{\Theta}^\R_i$ is $1$ for a real gluon and $0$ for a virtual one.

When the operator $\hat{\cU}_m$ is applied to the squared amplitudes and the sum over configurations is performed with the help of eq.~\eqref{eq:softestV}, the result at $m^{\rm th}$ order takes the form (cf.~eqs.~(3.2), (3.15) and (3.28) of ref.~\cite{Khelifa-Kerfa:2015mma}):
\begin{align}\label{eq:UW}
 \sum_{\X}\hat{\cU}_m\,\cW^\X_{12\cdots m} = -\prod_{i=1}^m\Theta^\rho_i\;\Theta^\inn_m\sum_{\x_1\cdots \x_{m-1}}\Bigg(\prod_{i:\, \x_i=\R}\Theta^\out_i\Bigg)\cW^{\x_1\cdots \x_{m-1}\R}_{12\cdots m}\,.
\end{align}
In words, the softest gluon is real and lies in $\mathcal{H}_R$, every harder real gluon is confined to $\mathcal{H}_L$ by a factor $\Theta^\out_i$, and the directions of the virtual gluons are not restricted at all. Since each squared amplitude is the sum of a reducible and an irreducible part, the distribution at a given order consists of reducible contributions, which are products of lower-order results, and one new irreducible contribution. Up to four loops one has \cite{Khelifa-Kerfa:2015mma}:
\begin{subequations}
\begin{align}\label{eq:Sigma4}
 \S(\rho) &= \S^{\mr P}(\rho)\times\S^\NG(\rho)\,,
\end{align}
with
\begin{align}\label{eq:Sigma4-P+NG}
\S^{\mr P}(\rho) &=\exp\left(\S^{\mr P}_1\right)=\exp\left(-\CF\,\asb\,L^2\right),\notag\\
\S^\NG(\rho) &= 1+\S^\NG_2+\S^\NG_3+\S^\NG_4+\mathcal{O}(\as^5)\,,
\end{align}
\end{subequations}
where $L=\ln(1/\rho)$, the factor $\S^{\mr P}$ is the Sudakov form factor of primary emissions, and the non-global contributions read
\begin{subequations}\label{eq:NG234}
\begin{align}
 \S^\NG_2 &= -\frac{\Lb^2}{2!}\,\CF\CA\,\zeta_2\,,\qquad \S^\NG_3 = +\frac{\Lb^3}{3!}\,\CF\CAsq\,\zeta_3\,,  \\
\S^\NG_4 &=\frac{1}{2!}\left(\S^\NG_2\right)^2+\S^\irr_4\,, \qquad
 \S^\irr_4 = -\frac{\Lb^4}{4!}\,\CF\CAcub\,\zeta_4\left[\frac{29}{8}+\left(\frac{\CF}{\CA}-\frac{1}{2}\right)\right],
\end{align}
\end{subequations}
with $\Lb=\asb\,L$ and $\zeta_n$ the Riemann zeta function evaluated at $n$. For the non-global contributions the integrals over the transverse-momentum fractions $x_i$ decouple from the angular ones and give, at $n^{\rm th}$ order and at single-logarithmic accuracy, the factor $L^n/n!$. Following ref.~\cite{Khelifa-Kerfa:2015mma}, we use the short-hand notation $\d\Pi_{12\cdots m}=\prod_{i=1}^m\d\Phi_i\,\Theta^\rho_i$.

\subsection{NGLs at five loops}
\label{sec:NGLs_5Loops}

At five loops the distribution follows from eqs.~\eqref{eq:Sigma_m} and \eqref{eq:UW} with $m=5$. Inserting the squared amplitudes of section~\ref{sec:EikAmp_FiveLoops}, it separates into a reducible piece, $\S^{\mr r}_5$, and an irreducible one, $\S^\irr_5$. The reducible piece consists of the fifth-order term of the expansion of the Sudakov factor, the products of powers of the one-loop primary term $\S^{\mr P}_1$ with lower-order NGLs, and the product of the two- and three-loop NGLs \cite{Khelifa-Kerfa:2015mma}:
\begin{align}\label{eq:S5_red}
 \S^{\mr r}_5(\rho) = \frac{1}{5!}\left(\S^{\mr P}_1\right)^5+\frac{1}{3!}\left(\S^{\mr P}_1\right)^3\times\S^\NG_2+\frac{1}{2!}\left(\S^{\mr P}_1\right)^2\times\S^\NG_3+\S^{\mr P}_1\times\S^\NG_4+\S^\NG_2\times\S^\NG_3\,.
\end{align}
The irreducible piece is given by:
\begin{align}\label{eq:S5irr_A}
 \S^\irr_5 = -&\int_{x_1>x_2>x_3>x_4>x_5}\d\Pi_{12345}\,\Theta^\out_1\,\Theta^\inn_5\,\times\notag\\
 &\times\Big(\oW^{\R\V\V\V\R}_{12345}+\Theta^\out_2\,\oW^{\R\R\V\V\R}_{12345}+\Theta^\out_3\,\oW^{\R\V\R\V\R}_{12345}+\Theta^\out_4\,\oW^{\R\V\V\R\R}_{12345}\,+\notag\\
 &\qquad+\Theta^\out_2\Theta^\out_3\,\oW^{\R\R\R\V\R}_{12345}+\Theta^\out_2\Theta^\out_4\,\oW^{\R\R\V\R\R}_{12345}+\Theta^\out_3\Theta^\out_4\,\oW^{\R\V\R\R\R}_{12345}\,+\notag\\
 &\qquad+\Theta^\out_2\Theta^\out_3\Theta^\out_4\,\oW^{\R\R\R\R\R}_{12345}\Big)\,.
\end{align}
Each term of eq.~\eqref{eq:S5irr_A} diverges when integrated on its own, and only the complete sum is finite. As at three and four loops \cite{Khelifa-Kerfa:2015mma}, we reorganise it into terms that are \emph{individually finite}. This is achieved by inserting the identity $1=\Theta^\inn_i+\Theta^\out_i$ for each of the gluons $k_2$, $k_3$ and $k_4$ whenever it is virtual, and collecting the terms that share the same product of step functions:
\begin{align}\label{eq:S5_FiniteSplitting}
 \S^\irr_5 = -&\int_{x_1>x_2>x_3>x_4>x_5}\d\Pi_{12345}\,\Theta^\out_1\,\Theta^\inn_5\,\times\Big\{
 \Theta^\inn_2\Theta^\inn_3\Theta^\inn_4\;\oW^{\R\V\V\V\R}_{12345}\,+\notag\\
 &+\Theta^\out_2\Theta^\inn_3\Theta^\inn_4\left(\oW^{\R\V\V\V\R}_{12345}+\oW^{\R\R\V\V\R}_{12345}\right)
 +\Theta^\inn_2\Theta^\out_3\Theta^\inn_4\left(\oW^{\R\V\V\V\R}_{12345}+\oW^{\R\V\R\V\R}_{12345}\right)+\notag\\
 &+\Theta^\inn_2\Theta^\inn_3\Theta^\out_4\left(\oW^{\R\V\V\V\R}_{12345}+\oW^{\R\V\V\R\R}_{12345}\right)+\notag\\
 &+\Theta^\out_2\Theta^\out_3\Theta^\inn_4\left(\oW^{\R\V\V\V\R}_{12345}+\oW^{\R\V\R\V\R}_{12345}+\oW^{\R\R\V\V\R}_{12345}+\oW^{\R\R\R\V\R}_{12345}\right)+\notag\\
 &+\Theta^\out_2\Theta^\inn_3\Theta^\out_4\left(\oW^{\R\V\V\V\R}_{12345}+\oW^{\R\V\V\R\R}_{12345}+\oW^{\R\R\V\V\R}_{12345}+\oW^{\R\R\V\R\R}_{12345}\right)+\notag\\
 &+\Theta^\inn_2\Theta^\out_3\Theta^\out_4\left(\oW^{\R\V\V\V\R}_{12345}+\oW^{\R\V\V\R\R}_{12345}+\oW^{\R\V\R\V\R}_{12345}+\oW^{\R\V\R\R\R}_{12345}\right)+\notag\\
 &+\Theta^\out_2\Theta^\out_3\Theta^\out_4\,\Big(\oW^{\R\V\V\V\R}_{12345}+\oW^{\R\V\V\R\R}_{12345}+\oW^{\R\V\R\V\R}_{12345}+\oW^{\R\R\V\V\R}_{12345}+\oW^{\R\V\R\R\R}_{12345}\,+\notag\\
 &\hspace{75pt}+\oW^{\R\R\V\R\R}_{12345}+\oW^{\R\R\R\V\R}_{12345}+\oW^{\R\R\R\R\R}_{12345}\Big)\Big\}\,.
\end{align}
In each of the eight terms above the gluons that are inside the measured hemisphere $\mathcal{H}_R$ are either virtual or the softest. It follows that only gluons which are \emph{outside} the measured hemisphere can be \emph{emitters}, and the integrands are consequently free of any collinear singularities along the directions of the gluons inside $\mathcal{H}_R$. The integrals over the $x_i$ yield the factor $L^5/5!$ and we write
\begin{align}\label{eq:S5def}
 \S^\irr_5 = \frac{\Lb^5}{5!}\times S_5\,,\qquad S_5=S_5^{\rm A}+S_5^{\rm B}+\cdots+S_5^{\rm H}\,,
\end{align}
where $S_5^{\rm A},\dots,S_5^{\rm H}$ are the angular integrals of the eight terms of eq.~\eqref{eq:S5_FiniteSplitting}, in the order shown therein. Explicitly, each of them is of the form\footnote{The factor $(1/2)^5$ originating from the phase space \eqref{eq:Sigma_m}, $\prod_{i=1}^5\d\eta_i\,\d\phi_i/4\pi$, has been absorbed into the integrand $\mathcal{I}_5$.}
\begin{align}\label{eq:S5part}
 S_5^{\rm P} = -\int\prod_{i=1}^5\d\eta_i\,\frac{\d\phi_i}{2\pi}\;\Theta_{\rm P}\;\mathcal{I}_5^{\rm P}\,,
\end{align}
where $\Theta_{\rm P}$ stands for the product of step functions of part P and $\mathcal{I}_5^{\rm P}$ is $1/2^5$ times the corresponding sum of irreducible squared amplitudes. Using the results of section~\ref{sec:EikAmp_FiveLoops} the eight integrands are found to be:
\begin{subequations}\label{eq:I5}
\begin{align}
 \mathcal{I}_5^{\rm A} &= -\frac{\CF\CAfour}{16}\;\cA^{12}_{ab}\,\cAb^{13}_{ab}\,\cAb^{14}_{ab}\,\cAb^{15}_{ab}\,,\\
 \mathcal{I}_5^{\rm B} &= +\frac{\CF\CAfour}{16}\Big(\cA^{13}_{ab}\fAb^{1245}_{ab}+\cA^{14}_{ab}\fAb^{1235}_{ab}+\cA^{15}_{ab}\fAb^{1234}_{ab}+\bbA^{12345}_{ab}+\cA^{14}_{ab}\cAb^{15}_{ab}\cBb^{123}_{ab}\,+\notag\\
 &\qquad+\cA^{13}_{ab}\cAb^{15}_{ab}\cBb^{124}_{ab}+\cA^{13}_{ab}\cAb^{14}_{ab}\cBb^{125}_{ab}\Big)+\frac{\CF\CAcub}{8}\left(\CF-\frac{\CA}{2}\right)\cG^{\R\R\V\V\R}_{12345}\,,\\
 \mathcal{I}_5^{\rm C} &= +\frac{\CF\CAfour}{16}\Big(\cA^{12}_{ab}\fAb^{1345}_{ab}+\cA^{12}_{ab}\cAb^{15}_{ab}\cBb^{134}_{ab}+\cA^{12}_{ab}\cAb^{14}_{ab}\cBb^{135}_{ab}\Big)+\notag\\
 &\quad+\frac{\CF\CAcub}{8}\left(\CF-\frac{\CA}{2}\right)\cAb^{12}_{ab}\,\bA^{1345}_{ab}\,,\\
 \mathcal{I}_5^{\rm D} &= +\frac{\CF\CAfour}{16}\;\cA^{12}_{ab}\,\cAb^{13}_{ab}\,\cBb^{145}_{ab}\,,\\
 \mathcal{I}_5^{\rm E} &= -\frac{\CF\CAfour}{16}\Big(\cB^{125}_{ab}\cBb^{134}_{ab}+\cB^{124}_{ab}\cBb^{135}_{ab}+\cA^{15}_{ab}\cCb^{1234}_{ab}+\cA^{14}_{ab}\cCb^{1235}_{ab}+\fAt^{12435}_{ab}+\fAt^{12534}_{ab}+\fB^{12345}_{ab}\Big)+\notag\\
 &\quad+\frac{\CF\CAcub}{8}\left(\CF-\frac{\CA}{2}\right)\left(\cN^{\R\R\V\V\R}_{12345}+\cN^{\R\R\R\V\R}_{12345}\right),\\
 \mathcal{I}_5^{\rm F} &= -\frac{\CF\CAfour}{16}\Big(\cB^{123}_{ab}\cBb^{145}_{ab}+\cA^{13}_{ab}\cCb^{1245}_{ab}+\fAt^{12345}_{ab}\Big)-\frac{\CF\CAcub}{8}\left(\CF-\frac{\CA}{2}\right)\bA^{123\{45\}}_{ab}\,,\\
 \mathcal{I}_5^{\rm G} &= -\frac{\CF\CAfour}{16}\;\cA^{12}_{ab}\,\cCb^{1345}_{ab}\,,\\
 \mathcal{I}_5^{\rm H} &= +\frac{\CF\CAfour}{16}\;\cD^{12345}_{ab}\,.
\end{align}
\end{subequations}
A few points are worth noting from the above expressions. Firstly, each large-$\Nc$ term corresponds to a cascade in which the gluons inside $\mathcal{H}_R$ are emitted but never emit, and every gluon outside $\mathcal{H}_R$ emits at least one softer gluon. The total number of such terms in the eight parts is $24$, the same as in eq.~\eqref{eq:W5tilde}. Secondly, the finite-$\Nc$ contributions cancel out identically in part H, in which every real/virtual configuration of the gluons $k_2$, $k_3$ and $k_4$ is summed over. The totally irreducible functions cancel by virtue of the sum rule \eqref{eq:sumrule5}, and the terms of the last line of eq.~\eqref{eq:W5tilde} cancel between real and virtual configurations. They are also absent in parts A, D and G, which follow through the factorised form \eqref{eq:RVfact} from lower-order parts that are themselves free of such contributions (see section~\ref{sec:Properties}). Thirdly, the finite-$\Nc$ integrands of parts B, C and F are given in closed form by eqs.~\eqref{eq:boldA}, \eqref{eq:G5-UTD} and \eqref{eq:N5relations}, and it is only part E that requires the lengthy function $\cN^{\R\R\R\V\R}_{12345}$.

To evaluate the integrals \eqref{eq:S5part} we first integrate over the directions of all gluons that are inside $\mathcal{H}_R$. Since the latter are never emitters, their antenna functions only involve the directions of the harder gluons outside $\mathcal{H}_R$ and those of the quark and anti-quark. The corresponding integrations can be carried out analytically, for any number of such gluons, using the results of appendix~\ref{app:AngInt}. In particular the $X$-channel functions \eqref{eq:TUD} integrate to remarkably simple expressions. The remaining integrations, over the directions of the gluons outside $\mathcal{H}_R$, are then done analytically when feasible and numerically otherwise. For part A one readily finds, using eq.~\eqref{eq:Ain},
\begin{align}\label{eq:S5A}
 S_5^{\rm A} = 2\,\CF\CAfour\int_{-\infty}^0\d\eta_1\ln^4\left(1-e^{2\eta_1}\right) = \CF\CAfour\times 24\,\zeta_5\,.
\end{align}
For parts B and C, the two parts with two gluons outside $\mathcal{H}_R$ that have a finite-$\Nc$ contribution, the latter is computed analytically in appendix~\ref{app:AngInt}. All the remaining integrals, including the large-$\Nc$ contributions of these two parts, are evaluated by Monte Carlo integration. Writing
\begin{align}\label{eq:S5P}
 S_5^{\rm P} = \CF\CAfour\;a_5^{\rm P}+\CF\CAcub\left(\CF-\frac{\CA}{2}\right)b_5^{\rm P}\,,
\end{align}
our results for the coefficients $a_5^{\rm P}$ and $b_5^{\rm P}$ are reported in table~\ref{tab:S5}. Every integral that we could evaluate analytically turned out to be a combination of $\zeta_5$ and $\zeta_2\zeta_3$ with simple rational coefficients. For the coefficients that were computed numerically we therefore also quote in the table the simplest such combinations that reproduce the numerical values within their errors. For the large-$\Nc$ coefficients $a_5^{\rm P}$ the quoted combinations add up exactly to the known large-$\Nc$ result (see section~\ref{sec:Comparison}). For the finite-$\Nc$ coefficient of part E several combinations of comparable simplicity are compatible with the numerical value, and we therefore do not quote any.

\begin{table}[t]
\centering
\renewcommand{\arraystretch}{1.25}
\begin{tabular}{cccccc}
\toprule
Part & gluons outside $\mathcal{H}_R$ & \multicolumn{2}{c}{$a_5^{\rm P}$} & \multicolumn{2}{c}{$b_5^{\rm P}$}\\
\cmidrule(lr){3-4}\cmidrule(lr){5-6}
 & & numerical & closed form & numerical & closed form\\
\midrule
A & $k_1$ & $24.8870(39)$ & $24\,\zeta_5\,^\dagger$ & -- & \\
B & $k_1,k_2$ & $-19.548(28)$ & $-\frac{87}{4}\zeta_5+\frac{3}{2}\zeta_2\zeta_3$ & $5.9311(20)$ & $3\,\zeta_2\zeta_3\,^\dagger$\\
C & $k_1,k_3$ & $-6.382(28)$ & $-\frac{19}{2}\zeta_5+\frac{7}{4}\zeta_2\zeta_3$ & $1.13320(79)$ & $3\,\zeta_5-\zeta_2\zeta_3\,^\dagger$\\
D & $k_1,k_4$ & $-1.7454(43)$ & $-\frac{11}{2}\zeta_5+2\,\zeta_2\zeta_3$ & -- & \\
E & $k_1,k_2,k_3$ & $11.7479(79)$ & $18\,\zeta_5-\frac{7}{2}\zeta_2\zeta_3$ & $-26.4325(27)$ & \\
F & $k_1,k_2,k_4$ & $4.088(26)$ & $\frac{35}{4}\zeta_5-\frac{5}{2}\zeta_2\zeta_3$ & $-0.9414(23)$ & $\zeta_5-\zeta_2\zeta_3$\\
G & $k_1,k_3,k_4$ & $2.5038(91)$ & $\frac{23}{4}\zeta_5-\frac{7}{4}\zeta_2\zeta_3$ & -- & \\
H & $k_1,k_2,k_3,k_4$ & $-4.749(27)$ & $-\frac{45}{4}\zeta_5+\frac{7}{2}\zeta_2\zeta_3$ & -- & \\
\midrule
sum & & $\aFiveSum$ & $\tfrac{17}{2}\zeta_5+\zeta_2\zeta_3$ & $\betaFivePlain$ & \\
\bottomrule
\end{tabular}
\caption{Contributions of the eight finite parts of eq.~\eqref{eq:S5_FiniteSplitting} to the irreducible five-loop coefficient, eq.~\eqref{eq:S5P}. Closed forms marked with a dagger are established analytically (eq.~\eqref{eq:S5A} and appendix~\ref{app:AngInt}); the others are the simplest combinations of $\zeta_5$ and $\zeta_2\zeta_3$ that are compatible with the numerical values. A dash indicates that the corresponding integrand vanishes identically.}
\label{tab:S5}
\end{table}

Summing up all parts we find for the irreducible contribution at five loops:
\begin{subequations}\label{eq:S5irr}
\begin{align}
 \S^\irr_5 &= \frac{\Lb^5}{5!}\,\CF\CAfour\,\zeta_5\left[\alpha_5+\beta_5\left(\frac{\CF}{\CA}-\frac{1}{2}\right)\right]\label{eq:S5irr_a}\\
 &= \frac{\Lb^5}{5!}\left[\left(\alpha_5-\frac{\beta_5}{2}\right)\CF\CAfour\,\zeta_5+a\,\beta_5\,\CFsq\CAcub\,\zeta_2\zeta_3\right],\label{eq:S5irr_b}
\end{align}
\end{subequations}
where $a=\zeta_5/\zeta_2\zeta_3\simeq0.5244$ and
\begin{align}\label{eq:alpha5beta5}
 \alpha_5 = \frac{17}{2}+\frac{1}{a}\simeq 10.407\,,\qquad\qquad \beta_5 = \betaFive\,.
\end{align}
Eqs.~\eqref{eq:S5irr} are precisely the forms anticipated in ref.~\cite{Khelifa-Kerfa:2015mma} (eq.~(3.31) therein), with the constant coefficients $\alpha$ and $\beta$ now fully determined. In terms of the coefficients of table~\ref{tab:S5} one has $\alpha_5\,\zeta_5=\sum_{\rm P}a_5^{\rm P}$ and $\beta_5\,\zeta_5=\sum_{\rm P}b_5^{\rm P}$. Our numerical result for the former, $\sum_{\rm P}a_5^{\rm P}=\aFiveSum$, is in agreement with the analytical value $\frac{17}{2}\zeta_5+\zeta_2\zeta_3\simeq10.791$ that was deduced in ref.~\cite{Khelifa-Kerfa:2015mma} from the comparison with the large-$\Nc$ result of SZ \cite{Schwartz:2014wha}.
The value of $\beta_5$, on the other hand, is far from the educated guess $\beta=2/a\simeq3.81$ made therein (eq.~(4.4) of the said reference). The latter was based on the assumption that, just like at four loops, the term $\CFsq\CAcub$ only comes multiplied by the product $\zeta_2\zeta_3$ with a simple coefficient. This assumption is clearly not supported by the explicit calculation. Part E alone, in which three energy-ordered gluons outside $\mathcal{H}_R$ coherently emit two softer gluons into it, yields a large negative contribution. For $\Nc=3$, the finite-$\Nc$ correction in eq.~\eqref{eq:S5irr_a} increases the large-$\Nc$ coefficient by about $\finiteFive\%$, to be compared with a decrease of $1.5\%$ at four loops, eqs.~\eqref{eq:NG234}. Adding the reducible term that is free of the Sudakov factor, the complete five-loop NGLs contribution is (cf.~eq.~(3.32) of ref.~\cite{Khelifa-Kerfa:2015mma}):
\begin{align}\label{eq:S5NG}
 \S^\NG_5 = \S^\NG_2\times\S^\NG_3+\S^\irr_5
 = \frac{\Lb^5}{5!}\left[\left(\alpha_5-\frac{\beta_5}{2}\right)\CF\CAfour\,\zeta_5-\left(10-a\,\beta_5\right)\CFsq\CAcub\,\zeta_2\zeta_3\right].
\end{align}

\subsection{NGLs at six loops}
\label{sec:NGLs_6Loops}

The six-loop calculation follows the same steps. Starting from eqs.~\eqref{eq:Sigma_m} and \eqref{eq:UW} with $m=6$ and inserting the squared amplitudes of section~\ref{sec:EikAmp_SixLoops}, we again find a reducible and an irreducible piece. The former is:
\begin{align}\label{eq:S6_red}
 \S^{\mr r}_6(\rho) &= \frac{1}{6!}\left(\S^{\mr P}_1\right)^6+\frac{1}{4!}\left(\S^{\mr P}_1\right)^4\times\S^\NG_2+\frac{1}{3!}\left(\S^{\mr P}_1\right)^3\times\S^\NG_3+\frac{1}{2!}\left(\S^{\mr P}_1\right)^2\times\S^\NG_4\,+\notag\\
 &+\S^{\mr P}_1\times\S^\NG_5+\frac{1}{3!}\left(\S^\NG_2\right)^3+\frac{1}{2!}\left(\S^\NG_3\right)^2+\S^\NG_2\times\S^\irr_4\,.
\end{align}
The last three terms do not involve the Sudakov factor and are products of NGLs of lower orders. Notice that it is the irreducible four-loop contribution $\S^\irr_4$ that appears in the last term, since the term $\S^\NG_2\times(\S^\NG_2)^2/2!$ is already accounted for by the factor $(\S^\NG_2)^3/3!$. The irreducible piece reads:
\begin{align}\label{eq:S6irr_A}
 \S^\irr_6 = -&\int_{x_1>x_2>\cdots>x_6}\d\Pi_{123456}\,\Theta^\out_1\,\Theta^\inn_6\,\times\notag\\
 &\times\Big(\oW^{\R\V\V\V\V\R}_{123456}+\Theta^\out_2\,\oW^{\R\R\V\V\V\R}_{123456}+\Theta^\out_3\,\oW^{\R\V\R\V\V\R}_{123456}+\Theta^\out_4\,\oW^{\R\V\V\R\V\R}_{123456}\,+\notag\\
 &\quad+\Theta^\out_5\,\oW^{\R\V\V\V\R\R}_{123456}+\Theta^\out_2\Theta^\out_3\,\oW^{\R\R\R\V\V\R}_{123456}+\Theta^\out_2\Theta^\out_4\,\oW^{\R\R\V\R\V\R}_{123456}\,+\notag\\
 &\quad+\Theta^\out_2\Theta^\out_5\,\oW^{\R\R\V\V\R\R}_{123456}+\Theta^\out_3\Theta^\out_4\,\oW^{\R\V\R\R\V\R}_{123456}+\Theta^\out_3\Theta^\out_5\,\oW^{\R\V\R\V\R\R}_{123456}\,+\notag\\
 &\quad+\Theta^\out_4\Theta^\out_5\,\oW^{\R\V\V\R\R\R}_{123456}+\Theta^\out_2\Theta^\out_3\Theta^\out_4\,\oW^{\R\R\R\R\V\R}_{123456}+\Theta^\out_2\Theta^\out_3\Theta^\out_5\,\oW^{\R\R\R\V\R\R}_{123456}\,+\notag\\
 &\quad+\Theta^\out_2\Theta^\out_4\Theta^\out_5\,\oW^{\R\R\V\R\R\R}_{123456}+\Theta^\out_3\Theta^\out_4\Theta^\out_5\,\oW^{\R\V\R\R\R\R}_{123456}\,+\notag\\
 &\quad+\Theta^\out_2\Theta^\out_3\Theta^\out_4\Theta^\out_5\,\oW^{\R\R\R\R\R\R}_{123456}\Big)\,,
\end{align}
which contains, in addition to the $\CF\CAfive$ and $\CFsq\CAfour$ terms, a new colour structure, $\CFcub\CAcub$. Proceeding as at five loops, i.e., inserting $1=\Theta^\inn_i+\Theta^\out_i$ for each of the gluons $k_2,\dots,k_5$ whenever it is virtual, the above integral splits into the following sum of sixteen \emph{finite} terms:
\begin{align}\label{eq:S6_FiniteSplitting}
 \S^\irr_6 = -&\int_{x_1>x_2>\cdots>x_6}\d\Pi_{123456}\,\Theta^\out_1\,\Theta^\inn_6\,\times\Big\{\notag\\
&\phantom{+}\Theta^\inn_2\Theta^\inn_3\Theta^\inn_4\Theta^\inn_5\;\oW^{\R\V\V\V\V\R}_{123456}\,+\notag\\
&+\Theta^\out_2\Theta^\inn_3\Theta^\inn_4\Theta^\inn_5\,\Big(\oW^{\R\V\V\V\V\R}_{123456}+\oW^{\R\R\V\V\V\R}_{123456}\Big)\,+\notag\\
&+\Theta^\inn_2\Theta^\out_3\Theta^\inn_4\Theta^\inn_5\,\Big(\oW^{\R\V\V\V\V\R}_{123456}+\oW^{\R\V\R\V\V\R}_{123456}\Big)\,+\notag\\
&+\Theta^\inn_2\Theta^\inn_3\Theta^\out_4\Theta^\inn_5\,\Big(\oW^{\R\V\V\V\V\R}_{123456}+\oW^{\R\V\V\R\V\R}_{123456}\Big)\,+\notag\\
&+\Theta^\inn_2\Theta^\inn_3\Theta^\inn_4\Theta^\out_5\,\Big(\oW^{\R\V\V\V\V\R}_{123456}+\oW^{\R\V\V\V\R\R}_{123456}\Big)\,+\notag\\
&+\Theta^\out_2\Theta^\out_3\Theta^\inn_4\Theta^\inn_5\,\Big(\oW^{\R\V\V\V\V\R}_{123456}+\oW^{\R\R\V\V\V\R}_{123456}+\oW^{\R\V\R\V\V\R}_{123456}+\oW^{\R\R\R\V\V\R}_{123456}\Big)\,+\notag\\
&+\Theta^\out_2\Theta^\inn_3\Theta^\out_4\Theta^\inn_5\,\Big(\oW^{\R\V\V\V\V\R}_{123456}+\oW^{\R\R\V\V\V\R}_{123456}+\oW^{\R\V\V\R\V\R}_{123456}+\oW^{\R\R\V\R\V\R}_{123456}\Big)\,+\notag\\
&+\Theta^\out_2\Theta^\inn_3\Theta^\inn_4\Theta^\out_5\,\Big(\oW^{\R\V\V\V\V\R}_{123456}+\oW^{\R\R\V\V\V\R}_{123456}+\oW^{\R\V\V\V\R\R}_{123456}+\oW^{\R\R\V\V\R\R}_{123456}\Big)\,+\notag\\
&+\Theta^\inn_2\Theta^\out_3\Theta^\out_4\Theta^\inn_5\,\Big(\oW^{\R\V\V\V\V\R}_{123456}+\oW^{\R\V\R\V\V\R}_{123456}+\oW^{\R\V\V\R\V\R}_{123456}+\oW^{\R\V\R\R\V\R}_{123456}\Big)\,+\notag\\
&+\Theta^\inn_2\Theta^\out_3\Theta^\inn_4\Theta^\out_5\,\Big(\oW^{\R\V\V\V\V\R}_{123456}+\oW^{\R\V\R\V\V\R}_{123456}+\oW^{\R\V\V\V\R\R}_{123456}+\oW^{\R\V\R\V\R\R}_{123456}\Big)\,+\notag\\
&+\Theta^\inn_2\Theta^\inn_3\Theta^\out_4\Theta^\out_5\,\Big(\oW^{\R\V\V\V\V\R}_{123456}+\oW^{\R\V\V\R\V\R}_{123456}+\oW^{\R\V\V\V\R\R}_{123456}+\oW^{\R\V\V\R\R\R}_{123456}\Big)\,+\notag\\
&+\Theta^\out_2\Theta^\out_3\Theta^\out_4\Theta^\inn_5\,\Big(\oW^{\R\V\V\V\V\R}_{123456}+\oW^{\R\R\V\V\V\R}_{123456}+\oW^{\R\V\R\V\V\R}_{123456}+\oW^{\R\V\V\R\V\R}_{123456}+\notag\\
&\hspace{75pt}+\oW^{\R\R\R\V\V\R}_{123456}+\oW^{\R\R\V\R\V\R}_{123456}+\oW^{\R\V\R\R\V\R}_{123456}+\oW^{\R\R\R\R\V\R}_{123456}\Big)\,+\notag\\
&+\Theta^\out_2\Theta^\out_3\Theta^\inn_4\Theta^\out_5\,\Big(\oW^{\R\V\V\V\V\R}_{123456}+\oW^{\R\R\V\V\V\R}_{123456}+\oW^{\R\V\R\V\V\R}_{123456}+\oW^{\R\V\V\V\R\R}_{123456}+\notag\\
&\hspace{75pt}+\oW^{\R\R\R\V\V\R}_{123456}+\oW^{\R\R\V\V\R\R}_{123456}+\oW^{\R\V\R\V\R\R}_{123456}+\oW^{\R\R\R\V\R\R}_{123456}\Big)\,+\notag\\
&+\Theta^\out_2\Theta^\inn_3\Theta^\out_4\Theta^\out_5\,\Big(\oW^{\R\V\V\V\V\R}_{123456}+\oW^{\R\R\V\V\V\R}_{123456}+\oW^{\R\V\V\R\V\R}_{123456}+\oW^{\R\V\V\V\R\R}_{123456}+\notag\\
&\hspace{75pt}+\oW^{\R\R\V\R\V\R}_{123456}+\oW^{\R\R\V\V\R\R}_{123456}+\oW^{\R\V\V\R\R\R}_{123456}+\oW^{\R\R\V\R\R\R}_{123456}\Big)\,+\notag\\
&+\Theta^\inn_2\Theta^\out_3\Theta^\out_4\Theta^\out_5\,\Big(\oW^{\R\V\V\V\V\R}_{123456}+\oW^{\R\V\R\V\V\R}_{123456}+\oW^{\R\V\V\R\V\R}_{123456}+\oW^{\R\V\V\V\R\R}_{123456}+\notag\\
&\hspace{75pt}+\oW^{\R\V\R\R\V\R}_{123456}+\oW^{\R\V\R\V\R\R}_{123456}+\oW^{\R\V\V\R\R\R}_{123456}+\oW^{\R\V\R\R\R\R}_{123456}\Big)\,+\notag\\
&+\Theta^\out_2\Theta^\out_3\Theta^\out_4\Theta^\out_5\,\Big(\oW^{\R\V\V\V\V\R}_{123456}+\oW^{\R\R\V\V\V\R}_{123456}+\oW^{\R\V\R\V\V\R}_{123456}+\oW^{\R\V\V\R\V\R}_{123456}+\notag\\
&\hspace{75pt}+\oW^{\R\V\V\V\R\R}_{123456}+\oW^{\R\R\R\V\V\R}_{123456}+\oW^{\R\R\V\R\V\R}_{123456}+\oW^{\R\R\V\V\R\R}_{123456}+\notag\\
&\hspace{75pt}+\oW^{\R\V\R\R\V\R}_{123456}+\oW^{\R\V\R\V\R\R}_{123456}+\oW^{\R\V\V\R\R\R}_{123456}+\oW^{\R\R\R\R\V\R}_{123456}+\notag\\
&\hspace{75pt}+\oW^{\R\R\R\V\R\R}_{123456}+\oW^{\R\R\V\R\R\R}_{123456}+\oW^{\R\V\R\R\R\R}_{123456}+\oW^{\R\R\R\R\R\R}_{123456}\Big)
 \Big\}\,.
\end{align}
The structure of the above splitting is evidently the same as that of eq.~\eqref{eq:S5_FiniteSplitting}, and holds at any loop order. There is a single term for each of the $2^{m-2}$ possible ways of distributing the gluons $k_2,\dots,k_{m-1}$ inside and outside $\mathcal{H}_R$, and it involves the sum of the irreducible squared amplitudes over all real/virtual configurations of the gluons that are outside $\mathcal{H}_R$, with the gluons that are inside it being virtual. Once again only gluons that are outside the measured hemisphere can be emitters, thus avoiding any collinear singularities. We label the sixteen terms of eq.~\eqref{eq:S6_FiniteSplitting}, in the order shown, as parts A to P. The integrals over the $x_i$ yield the factor $L^6/6!$ and we write
\begin{align}\label{eq:S6def}
 \S^\irr_6 = \frac{\Lb^6}{6!}\times S_6\,,\qquad S_6=S_6^{\rm A}+S_6^{\rm B}+\cdots+S_6^{\rm P}\,,\qquad
 S_6^{\rm P} = -\int\prod_{i=1}^6\d\eta_i\,\frac{\d\phi_i}{2\pi}\;\Theta_{\rm P}\;\mathcal{I}_6^{\rm P}\,,
\end{align}
where the superscript $\rm P$ in the last equality is a generic label that runs over the sixteen parts, from A to P (i.e., it does not refer only to the last term of the sum in the second equality), and the integrands are, from eqs.~\eqref{eq:W6tilde} and \eqref{eq:W6bb}, of the form
\begin{align}\label{eq:I6}
 \mathcal{I}_6^{\rm P} = \frac{\CF\CAfive}{32}\;\mathcal{L}^{\rm P}+\frac{\CF\CAfour}{16}\left(\CF-\frac{\CA}{2}\right)\cN^{\rm P}+\frac{\CF\CAcub}{8}\left(\CF-\frac{\CA}{2}\right)^2\cM^{\rm P}\,,
\end{align}
where $\mathcal{L}^{\rm P}$, $\cN^{\rm P}$ and $\cM^{\rm P}$ are the sums, over the configurations of part P, of the bracket of eq.~\eqref{eq:W6tilde} and of the functions $\cN$ and $\cM$ of eq.~\eqref{eq:W6bb}, respectively. As at five loops, each term in the large-$\Nc$ integrands $\mathcal{L}^{\rm P}$ represents a cascade in which the gluons inside $\mathcal{H}_R$ never emit and each gluon outside it emits at least one softer gluon. The $120$ terms of eq.~\eqref{eq:W6tilde} are distributed over the sixteen parts as shown in table~\ref{tab:S6}, and the explicit expressions of $\mathcal{L}^{\rm P}$ are given in appendix~\ref{app:LargeNc6}. For instance, for the first and last parts we have
\begin{align}\label{eq:L6AP}
 \mathcal{L}^{\rm A} = \cA^{12}_{ab}\,\cAb^{13}_{ab}\,\cAb^{14}_{ab}\,\cAb^{15}_{ab}\,\cAb^{16}_{ab}\,,\qquad\qquad
 \mathcal{L}^{\rm P} = \sA^{123456}_{ab}\,.
\end{align}
The finite-$\Nc$ integrands are substantially simplified by the factorisation property \eqref{eq:RVfact} and the relations \eqref{eq:N6relations}. They vanish identically for parts A, E, K, O and P, and for the remaining parts we find:
\begin{subequations}\label{eq:N6parts}
\begin{align}
 \cN^{\rm B} &= \cN^{\R\R\V\V\V\R}_{123456}\,, &
 \cN^{\rm C} &= -\cAb^{12}_{ab}\,\cG^{\R\R\V\V\R}_{13456}\,,\\
 \cN^{\rm D} &= -\cAb^{12}_{ab}\,\cAb^{13}_{ab}\,\bA^{1456}_{ab}\,, &
 \cN^{\rm F} &= \cN^{\rm B}+\cN^{\rm C}+\cN^{\R\R\R\V\V\R}_{123456}\,,\\
 \cN^{\rm G} &= \cN^{\rm B}+\cN^{\rm D}+\cN^{\R\R\V\R\V\R}_{123456}\,, &
 \cN^{\rm H} &= \cG^{\R\R\V\V\R}_{1234\{56\}}\,,\\
 \cN^{\rm I} &= -\cAb^{12}_{ab}\left(\cN^{\R\R\V\V\R}_{13456}+\cN^{\R\R\R\V\R}_{13456}\right), &
 \cN^{\rm J} &= +\cAb^{12}_{ab}\,\bA^{134\{56\}}_{ab}\,,\\
 \cN^{\rm M} &= \cN^{\R\R\V\V\R}_{1234\{56\}}+\cN^{\R\R\R\V\R}_{1234\{56\}}\,, &
 \cN^{\rm N} &= -\bA^{123\{456\}}_{ab}\,,\\
 \cN^{\rm L} &= \cN^{\rm I}+\sum_{\x_3\x_4}\cN^{\R\R \x_3\x_4\V\R}_{123456}\,, &&
\end{align}
\end{subequations}
and
\begin{align}\label{eq:M6parts}
 \cM^{\rm B} = \cM^{\R\R\V\V\V\R}_{123456}\,,\qquad
 \cM^{\rm F} = \cM^{\rm B}+\cM^{\R\R\R\V\V\R}_{123456}\,,\qquad
 \cM^{\rm G} = \cM^{\rm B}+\cM^{\R\R\V\R\V\R}_{123456}\,,
\end{align}
with $\cM^{\rm P}=0$ for all other parts. In the above expressions the five-loop functions with the subscript $13456$ are those of section~\ref{sec:EikAmp_FiveLoops} with the gluons $\{k_2,k_3,k_4,k_5\}$ relabelled as $\{k_3,k_4,k_5,k_6\}$. A subscript of the form $1234\{56\}$ means, as in eqs.~\eqref{eq:N5relations}, that the one-loop antenna $w^5_{ij}$ of the softest gluon of the corresponding five-loop function is replaced by the two-loop antenna $\cA^{56}_{ij}$, and $\bA^{123\{456\}}_{ab}$ is the four-loop pseudo-antenna \eqref{eq:boldA} with $w^4_{ij}$ replaced by the three-loop antenna $\cB^{456}_{ij}$. Hence the genuinely new six-loop functions only enter parts B, F, G and L, i.e., those in which gluon $k_2$ is outside $\mathcal{H}_R$ and both gluons $k_5$ and $k_6$ are inside it. Notice, in particular, that the second-order finite-$\Nc$ functions only enter three parts. We have verified eqs.~\eqref{eq:N6parts} and \eqref{eq:M6parts} against the explicit expressions of the squared amplitudes.

The integrations are carried out as at five loops. For part A we find, using eq.~\eqref{eq:Ain},
\begin{align}\label{eq:S6A}
 S_6^{\rm A} = 2\,\CF\CAfive\int_{-\infty}^0\d\eta_1\ln^5\left(1-e^{2\eta_1}\right) = -\CF\CAfive\times120\,\zeta_6\,.
\end{align}
For the parts with two gluons outside $\mathcal{H}_R$ that have a finite-$\Nc$ contribution (B, C and D) the latter reduces, after the integrations over the gluons inside $\mathcal{H}_R$, to simple integrals that we compute analytically in appendix~\ref{app:AngInt}. In the same appendix we show that the second-order finite-$\Nc$ contributions can be computed analytically: that of part B vanishes, while those of parts F and G are $3\,\zeta_6$ and $\zeta_6$, respectively. All other contributions are evaluated numerically by means of Monte Carlo integration. Writing
\begin{align}\label{eq:S6P}
 S_6^{\rm P} = -\,\CF\CAfive\;a_6^{\rm P}-\CF\CAfour\left(\CF-\frac{\CA}{2}\right)b_6^{\rm P}-\CF\CAcub\left(\CF-\frac{\CA}{2}\right)^2c_6^{\rm P}\,,
\end{align}
our results for the coefficients $a_6^{\rm P}$, $b_6^{\rm P}$ and $c_6^{\rm P}$ are reported in table~\ref{tab:S6}. Note that the entries for which a closed form is available are: $a_6^{\rm A}=120\,\zeta_6$, $b_6^{\rm B}=\tfrac{83}{4}\zeta_6+9\,\zeta_3^2$, $b_6^{\rm C}=\tfrac{21}{8}\zeta_6+\tfrac{9}{2}\zeta_3^2$, $b_6^{\rm D}=\tfrac{89}{24}\zeta_6-\zeta_3^2$, $c_6^{\rm F}=3\,\zeta_6$ and $c_6^{\rm G}=\zeta_6$ (appendix~\ref{app:AngInt}).

\begin{table}[t]
\centering
\renewcommand{\arraystretch}{1.2}
\begin{tabular}{cccccc}
\toprule
Part & gluons outside $\mathcal{H}_R$ & terms in $\mathcal{L}^{\rm P}$ & $a_6^{\rm P}$ & $b_6^{\rm P}$ & $c_6^{\rm P}$\\
\midrule
A & $k_1$ & $1$ & $122.109(35)$ & -- & --\\
B & $k_1,k_2$ & $15$ & $-113.18(16)$ & $34.1281(94)$ & $0$\\
C & $k_1,k_3$ & $7$ & $-43.84(11)$ & $9.1716(34)$ & --\\
D & $k_1,k_4$ & $3$ & $-17.18(13)$ & $2.3273(22)$ & --\\
E & $k_1,k_5$ & $1$ & $-5.069(31)$ & -- & --\\
F & $k_1,k_2,k_3$ & $31$ & $70.303(66)$ & $-215.172(27)$ & $3.05244(34)$\\
G & $k_1,k_2,k_4$ & $17$ & $33.099(86)$ & $-60.429(20)$ & $1.01756(30)$\\
H & $k_1,k_2,k_5$ & $7$ & $12.595(95)$ & $-3.2420(65)$ & --\\
I & $k_1,k_3,k_4$ & $7$ & $18.886(52)$ & $-38.366(18)$ & --\\
J & $k_1,k_3,k_5$ & $3$ & $7.67(11)$ & $-0.6384(33)$ & --\\
K & $k_1,k_4,k_5$ & $1$ & $6.029(44)$ & -- & --\\
L & $k_1,k_2,k_3,k_4$ & $15$ & $-31.95(10)$ & $54.006(44)$ & --\\
M & $k_1,k_2,k_3,k_5$ & $7$ & $-13.03(11)$ & $14.827(31)$ & --\\
N & $k_1,k_2,k_4,k_5$ & $3$ & $-7.72(14)$ & $1.524(10)$ & --\\
O & $k_1,k_3,k_4,k_5$ & $1$ & $-3.896(75)$ & -- & --\\
P & $k_1,k_2,k_3,k_4,k_5$ & $1$ & $9.85(32)$ & -- & --\\
\midrule
sum & & $120$ & $\aSixSum$ & $\bSixSum$ & $\cSixSum$\\
\bottomrule
\end{tabular}
\caption{Contributions of the sixteen finite parts of eq.~\eqref{eq:S6_FiniteSplitting} to the irreducible six-loop coefficient, eq.~\eqref{eq:S6P}. The values are obtained by Monte Carlo integration and the quoted errors are statistical, except for $c_6^{\rm B}=0$, which is exact (appendix~\ref{app:AngInt}). A dash indicates that the corresponding integrand vanishes identically.}
\label{tab:S6}
\end{table}

Summing up all parts we find for the irreducible contribution at six loops:
\begin{subequations}\label{eq:S6irr}
\begin{align}
 \S^\irr_6 &= -\frac{\Lb^6}{6!}\,\CF\CAfive\,\zeta_6\left[\alpha_6+\beta_6\left(\frac{\CF}{\CA}-\frac{1}{2}\right)+\gamma_6\left(\frac{\CF}{\CA}-\frac{1}{2}\right)^2\right]\label{eq:S6irr_a}\\
 &= -\frac{\Lb^6}{6!}\,\zeta_6\left[\left(\alpha_6-\frac{\beta_6}{2}+\frac{\gamma_6}{4}\right)\CF\CAfive+\left(\beta_6-\gamma_6\right)\CFsq\CAfour+\gamma_6\,\CFcub\CAcub\right],\label{eq:S6irr_b}
\end{align}
\end{subequations}
with
\begin{align}\label{eq:abc6}
 \alpha_6 = \frac{51163}{1344}+\frac{4\,\zeta_3^2}{\zeta_6}\simeq 43.749\,,\qquad \beta_6 = \betaSix\,,\qquad \gamma_6 = 4\,.
\end{align}
The value of $\gamma_6$ is exact. For the large-$\Nc$ coefficient our numerical result, $\alpha_6\,\zeta_6=\sum_{\rm P}a_6^{\rm P}=\aSixSum$, agrees with the analytical value $\tfrac{51163}{1344}\zeta_6+4\,\zeta_3^2\simeq44.508$ obtained by expanding the solution of the BMS equation (see section~\ref{sec:Comparison}). The coefficient $\beta_6$ is entirely new and is given by $\beta_6\,\zeta_6=\sum_{\rm P}b_6^{\rm P}=\bSixSum$. As at five loops, it is negative and large. It is dominated by part F, in which three gluons outside $\mathcal{H}_R$ coherently emit three softer gluons into it, and which is the analogue of part E at five loops. The finite-$\Nc$ corrections in eq.~\eqref{eq:S6irr_a} increase the large-$\Nc$ coefficient by about $\finiteSix\%$. The contribution of the second-order correction (the $\gamma_6$ term) to the latter increase is, however, small (only about $0.03\%$). The complete NGLs contribution at six loops is therefore:
\begin{align}\label{eq:S6NG}
 \S^\NG_6 = \frac{1}{3!}\left(\S^\NG_2\right)^3+\frac{1}{2!}\left(\S^\NG_3\right)^2+\S^\NG_2\times\S^\irr_4+\S^\irr_6\,.
\end{align}

\subsection{General properties of the finite parts}
\label{sec:Properties}

The calculations of the previous two subsections reveal a number of properties of the finite parts that considerably reduce the amount of new input needed at a given loop order. We collect them here. They follow from the structure of the eikonal squared-amplitudes of section~\ref{sec:EikAmp}, and we have checked all of them against the explicit five- and six-loop expressions. Below, $S_m^{\rm P}$ and $\mathcal{I}_m^{\rm P}$ denote the contribution and the integrand of part P at $m$ loops, defined as in eq.~\eqref{eq:S5part}.

\begin{enumerate}
\item[(i)] Gluon $k_2$ inside the measured hemisphere. In half of the $2^{m-2}$ parts at $m$ loops gluon $k_2$ is inside $\mathcal{H}_R$, and is therefore virtual. The factorisation property \eqref{eq:RVfact}, which holds at any loop order, then relates the integrand of such a part P to that of the $(m-1)$-loop part P$'$ that has the same distribution of the remaining gluons $k_1,k_3,\dots,k_m$, namely $\mathcal{I}_m^{\rm P}=-\frac{1}{2}\,\CA\,\cAb^{12}_{ab}\,\mathcal{I}_{m-1}^{\rm P'}$. Gluon $k_2$ only appears in the factor $\cAb^{12}_{ab}$, which integrates to $2\lambda_1$ with $\lambda_1=-\ln\left(1-e^{2\eta_1}\right)$ (eq.~\eqref{eq:Ain}). Hence
\begin{align}\label{eq:descend}
 S_m^{\rm P} = \CA\int\prod_{i\neq2}\d\eta_i\,\frac{\d\phi_i}{2\pi}\;\Theta_{\rm P'}\;\lambda_1\;\mathcal{I}_{m-1}^{\rm P'}\,.
\end{align}
That is, $S_m^{\rm P}$ is the integral that gives $S_{m-1}^{\rm P'}$ with the additional factor $-\CA\lambda_1$ in its integrand. At six loops parts A, C, D, E, I, J, K and O descend in this way from the five-loop parts A, B, C, D, E, F, G and H, respectively, as may be seen by comparing eqs.~\eqref{eq:I5} with table~\ref{tab:S6} and eqs.~\eqref{eq:N6parts}. Applying eq.~\eqref{eq:descend} repeatedly, down to the two-loop integrand $\mathcal{I}_2=\frac{1}{2}\,\CF\CA\,\cA^{12}_{ab}$, one obtains the contribution of the part in which all the gluons $k_2,\dots,k_{m-1}$ are inside $\mathcal{H}_R$ (part A) at any loop order:
\begin{align}\label{eq:SmA}
 S_m^{\rm A} = (-1)^{m-1}\,\CF\CA^{\!\!\! m-1}\;2\int_{-\infty}^0\d\eta_1\,\lambda_1^{m-1} = (-1)^{m-1}\,\CF\CA^{\!\!\! m-1}\,(m-1)!\,\zeta_m\,,
\end{align}
of which eqs.~\eqref{eq:S5A} and \eqref{eq:S6A} are the cases $m=5$ and $m=6$. This tower of terms is summed to all orders in appendix~\ref{app:Zeta}.

\item[(ii)] Gluon $k_{m-1}$ outside the measured hemisphere. The next-to-softest gluon is likewise outside $\mathcal{H}_R$ in half of the parts, in which case its real and virtual configurations are both summed over. At five and six loops this sum is given by lower-order functions in which the one-loop antenna of the softest gluon is replaced by the two-loop antenna (eqs.~\eqref{eq:N5relations} and \eqref{eq:N6relations}). No new finite-$\Nc$ function is thus needed for these parts. At six loops, for instance, the finite-$\Nc$ integrands of parts H, J, M and N follow from those of the five-loop parts B, C, E and F, respectively (eqs.~\eqref{eq:N6parts}). Together with property (i), this confines the genuinely new finite-$\Nc$ functions to the $2^{m-4}$ parts in which $k_2$ is outside and $k_{m-1}$ is inside $\mathcal{H}_R$, namely parts B and E at five loops and parts B, F, G and L at six loops.

\item[(iii)] All harder gluons outside the measured hemisphere. In the part in which all the gluons $k_1,\dots,k_{m-1}$ are outside $\mathcal{H}_R$, every real/virtual configuration of the intermediate gluons $k_2,\dots,k_{m-1}$ is summed over. The totally irreducible finite-$\Nc$ functions then cancel by virtue of the sum rules \eqref{eq:sumrule5} and \eqref{eq:sumrule6}, and the remaining finite-$\Nc$ terms, which involve lower-order functions, cancel in the sum over the real and virtual configurations. This part is thus free of finite-$\Nc$ contributions, and its integrand reduces to a single antenna function ($\cD^{12345}_{ab}$ at five loops and $\sA^{123456}_{ab}$ at six loops).
Property (i) extends this result to every part in which each intermediate gluon that is inside $\mathcal{H}_R$ is harder than each intermediate gluon that is outside it (at five loops, for instance, part G, with $k_2$ inside and $k_3$ and $k_4$ outside). Indeed, removing the inside gluon $k_2$ from such a part only removes the factor $-\frac{1}{2}\,\CA\,\cAb^{12}_{ab}$ from its integrand, and leaves a part of the same kind with one loop less. Repeating this step until no intermediate gluon is left inside $\mathcal{H}_R$ ends with an all-outside part. These parts are therefore also free of finite-$\Nc$ contributions and have a single large-$\Nc$ term. They are parts A, D, G and H at five loops and parts A, E, K, O and P at six loops.

\item[(iv)] Integration over the gluons inside the measured hemisphere. The $t$- and $u$-channel functions of a gluon that is inside $\mathcal{H}_R$ integrate to one and the same function, $-\sfX_{ij}$, and their difference $\Delta_n$ integrates to zero (eq.~\eqref{eq:TUD_in}). Every term of the finite-$\Nc$ functions that contains a factor $\Delta_n$ of such a gluon thus drops out. This is the reason why the second-order finite-$\Nc$ correction vanishes in part B at six loops. Moreover, after these integrations the coefficients of the new colour structures, $\CFsq\CAsq$ at four loops and $\CFcub\CAcub$ at six loops, are found to reduce to integrals of products of the single function $\sfX_{ij}$ (appendices~\ref{app:AngInt} and \ref{app:Zeta}).
\end{enumerate}

\subsection{Exponentiation and the all-orders ansatz}
\label{sec:Exponentiation}

The reducible contributions \eqref{eq:S5_red} and \eqref{eq:S6_red} are exactly those generated by the expansion of an exponential, which shows that the exponentiation of NGLs found in ref.~\cite{Khelifa-Kerfa:2015mma} extends to five and six loops. The NGLs factor may thus be written as:
\begin{align}\label{eq:SNG_exp}
 \S^\NG(\rho) = \exp\Bigg\{&-\frac{\Lb^2}{2!}\,\CF\CA\,\zeta_2+\frac{\Lb^3}{3!}\,\CF\CAsq\,\zeta_3-\frac{\Lb^4}{4!}\,\CF\CAcub\,\zeta_4\left[\frac{29}{8}+\left(\frac{\CF}{\CA}-\frac{1}{2}\right)\right]+\notag\\
 &+\frac{\Lb^5}{5!}\,\CF\CAfour\,\zeta_5\left[\alpha_5+\beta_5\left(\frac{\CF}{\CA}-\frac{1}{2}\right)\right]-\notag\\
 &-\frac{\Lb^6}{6!}\,\CF\CAfive\,\zeta_6\left[\alpha_6+\beta_6\left(\frac{\CF}{\CA}-\frac{1}{2}\right)+\gamma_6\left(\frac{\CF}{\CA}-\frac{1}{2}\right)^2\right]+\mathcal{O}(\as^7)\Bigg\}\,,
\end{align}
with the five- and six-loop coefficients given in eqs.~\eqref{eq:alpha5beta5} and \eqref{eq:abc6}, respectively. When expanded in powers of $\Lb$, this expression gives back every term of the distribution computed above through six loops, including the products of lower-order contributions. In the notation of eq.~(3.34) of ref.~\cite{Khelifa-Kerfa:2015mma} it reads:
\begin{align}\label{eq:SNG_Sn}
 \S^\NG(\rho) = \exp\left[-\frac{\CF}{\CA}\sum_{n\geq2}\frac{1}{n!}\,\cS_n\left(-\CA\Lb\right)^n\right],
\end{align}
where
\begin{align}\label{eq:Sn}
 \cS_2 &= \zeta_2\,,\qquad \cS_3=\zeta_3\,,\qquad \cS_4=\zeta_4\left[\frac{29}{8}+\eps\right],\notag\\
 \cS_5 &= \zeta_5\left[\alpha_5+\beta_5\,\eps\right],\qquad \cS_6=\zeta_6\left[\alpha_6+\beta_6\,\eps+\gamma_6\,\eps^2\right],
\end{align}
and we have introduced the short-hand notation $\eps=\CF/\CA-1/2=-1/2\Nc^2$ for the parameter that controls the finite-$\Nc$ corrections. As in eq.~(3.36) of ref.~\cite{Khelifa-Kerfa:2015mma}, the exponent may also be organised according to the colour factors $\mr C_{\mr F}^k\,\mr C_{\mr A}^{n-k}$:
\begin{align}\label{eq:SNG_Casimir}
 \S^\NG(\rho) = \exp\Bigg\{&-\frac{\Lb^2}{2!}\,\CF\CA\,\zeta_2+\frac{\Lb^3}{3!}\,\CF\CAsq\,\zeta_3-\frac{\Lb^4}{4!}\,\zeta_4\left[\frac{25}{8}\,\CF\CAcub+\CFsq\CAsq\right]+\notag\\
 &+\frac{\Lb^5}{5!}\,\zeta_5\left[\left(\alpha_5-\frac{\beta_5}{2}\right)\CF\CAfour+\beta_5\,\CFsq\CAcub\right]-\notag\\
 &-\frac{\Lb^6}{6!}\,\zeta_6\left[\left(\alpha_6-\frac{\beta_6}{2}+\frac{\gamma_6}{4}\right)\CF\CAfive+\left(\beta_6-\gamma_6\right)\CFsq\CAfour+\gamma_6\,\CFcub\CAcub\right]+\notag\\
 &+\mathcal{O}(\as^7)\Bigg\}\,.
\end{align}
Numerically, the coefficients of the various colour factors in eq.~\eqref{eq:SNG_Casimir} are: $\alpha_5-\beta_5/2\simeq\cfFiveA$ and $\beta_5\simeq\cfFiveB$ at five loops, and $\alpha_6-\beta_6/2+\gamma_6/4\simeq\cfSixA$, $\beta_6-\gamma_6\simeq\cfSixB$ and $\gamma_6=4$ at six loops.
Notice that these coefficients are individually large and largely cancel against each other. To see this, divide the square bracket of eq.~\eqref{eq:S6irr_b} by $\CF\CAfive$. It then becomes the square bracket of eq.~\eqref{eq:S6irr_a}, written in powers of $\CF/\CA$ instead of $\eps$. For $\Nc=3$ the three colour structures $\CF\CAfive$, $\CFsq\CAfour$ and $\CFcub\CAcub$ contribute $143.96$, $-89.97$ and $+0.79$, respectively, which add up to $54.78$. In the form \eqref{eq:S6irr_a} the same value is the sum of $\alpha_6\simeq43.75$, $\beta_6\,\eps\simeq+11.02$ and $\gamma_6\,\eps^2\simeq+0.01$, with $\eps=-1/18$. The large-$\Nc$ term dominates and the finite-$\Nc$ corrections are ordered in size. Thus the form \eqref{eq:SNG_exp}, which explicitly shows the finite-$\Nc$ corrections, is the more natural one.

Ref.~\cite{Khelifa-Kerfa:2015mma} proposed an all-orders ansatz for the term of order $\as^n$ in the exponent of the NGLs factor (eq.~(3.37a) therein), which in the present notation is:
\begin{align}\label{eq:ansatz}
 (-1)^{n-1}\,\frac{\Lb^n}{n!}\,\CF\CA^{\!\! \! n-1}\,\zeta_n\left[\alpha_n+\sum_{k=2}^{\lfloor n/2\rfloor}\sigma_{n,k}\left(\frac{\CF^{\!\!\! k-1}}{\CA^{\!\!\! k-1}}-\frac{1}{2^{k-1}}\right)\right],
\end{align}
where $\lfloor x\rfloor$ denotes the integer part of $x$, and the constants $\alpha_n$ and $\sigma_{n,k}$ have to be fixed by explicit calculation. Our results at five and six loops are in complete accordance with this form. At five loops only the term $k=2$ is present and one has $\sigma_{5,2}=\beta_5$. At six loops there are two terms, $k=2$ and $k=3$, and since $(\CF/\CA)^2-1/4=\eps^2+\eps$, eq.~\eqref{eq:S6irr_a} corresponds to
\begin{align}\label{eq:sigma6}
 \sigma_{6,2}=\beta_6-\gamma_6\,,\qquad\qquad \sigma_{6,3}=\gamma_6=4\,,
\end{align}
which are precisely the coefficients of the colour factors $\CFsq\CAfour$ and $\CFcub\CAcub$ in eq.~\eqref{eq:SNG_Casimir}. The ansatz \eqref{eq:ansatz} is equivalent to stating that the coefficient $\cS_n$ in eq.~\eqref{eq:SNG_Sn} is a polynomial in the finite-$\Nc$ parameter $\eps$ of degree $\lfloor n/2\rfloor-1$,
\begin{align}\label{eq:Sn_general}
 \cS_n = \zeta_n\left[\alpha_n+\beta_n\,\eps+\gamma_n\,\eps^2+\cdots\right].
\end{align}
A new colour structure thus arises only at even loop orders: $\CFsq\CAsq$ at four loops, $\CFcub\CAcub$ at six loops, and so on. This is a direct reflection of the structure of the eikonal squared-amplitudes discussed in section~\ref{sec:EikAmp_SixLoops}. It is worth noting that the coefficients of these new colour structures are remarkably simple, namely, $\zeta_4$ at four loops and $4\,\zeta_6$ at six loops. On the other hand, the second form of the ansatz (eq.~(3.37b) of ref.~\cite{Khelifa-Kerfa:2015mma}), in which the colour factors $\mr C_{\mr F}^k\,\mr C_{\mr A}^{n-k}$ are multiplied by the products $\zeta_k\,\zeta_{n-k}$, is equivalent to the first form up to the constant coefficients, and our results show that it offers no advantage, in the sense that neither the coefficient of $\CFsq\CAcub$ at five loops is a simple multiple of $\zeta_2\zeta_3$, nor the coefficient of $\CFcub\CAcub$ at six loops is a simple multiple of $\zeta_3^2$.

\begin{figure}[t]
\centering
\includegraphics[width=0.6\textwidth]{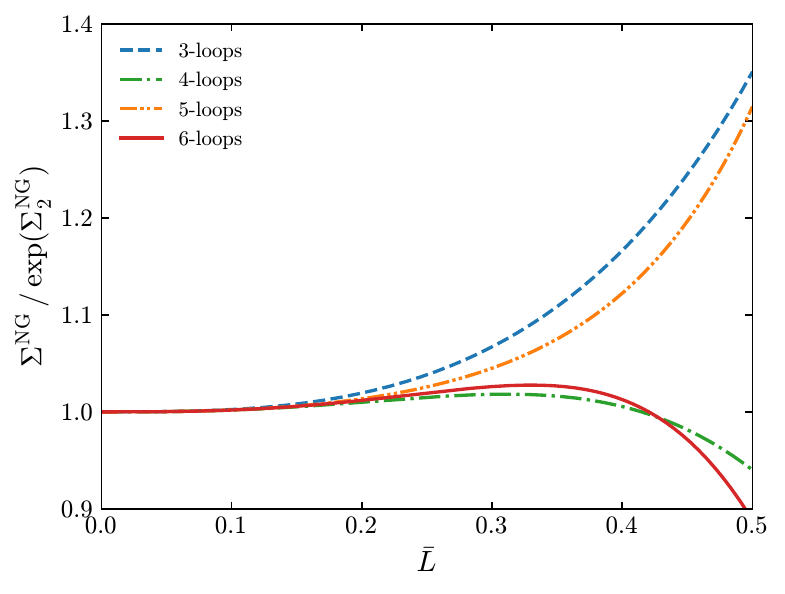}
\caption{The ratio $\S^\NG/\exp\left(\S^\NG_2\right)$ as a function of $\Lb=(\as/\pi)\ln(1/\rho)$ for $\Nc=3$, with the exponent of eq.~\eqref{eq:SNG_exp} truncated at three, four, five and six loops.}
\label{fig:ratio2loops}
\end{figure}

The signs of the successive terms in the exponent of eq.~\eqref{eq:SNG_exp} keep alternating at five and six loops. To gauge the size of the higher-loop terms relative to the leading two-loop one, figure~\ref{fig:ratio2loops} shows the ratio $\S^\NG/\exp(\S^\NG_2)$ with the exponent truncated at successive orders (it updates figure 2 of ref.~\cite{Khelifa-Kerfa:2015mma}). Each additional order moves the curve upwards when it is odd and downwards when it is even. The interval over which successive truncations agree with each other does, nevertheless, increase with the loop order. While the three- and four-loop curves start to separate at $\Lb\sim0.15$, the five- and six-loop ones overlap up to $\Lb\sim0.25$. In ref.~\cite{Khelifa-Kerfa:2015mma} it was anticipated that the inclusion of further orders would stabilise the result, because the $n^{\rm th}$ term carries the factor $\Lb^n/n!$ while $\zeta_n$ tends to $1$ at large $n$.
Our explicit results show that this suppression is to a large extent counterbalanced by the fast growth of the coefficients multiplying $\zeta_n$ in eq.~\eqref{eq:Sn}. We have $\cS_n/n!\simeq\SratioTwo,\,\SratioThree,\,\SratioFour,\,\SratioFive$ and $\SratioSix$ for $n=2,\dots,6$. Hence, from four loops onwards, each term in the exponent, which behaves like $(\CA\Lb)^n\,\cS_n/n!$, is only smaller than the previous one by a factor of about $(0.6$--$0.8)\times\CA\Lb$, instead of the factor $\CA\Lb/n$ that one would expect if the coefficients $\cS_n$ were of order one. The alternating series in the exponent thus converges only slowly for $\CA\Lb\sim1$, i.e., $\Lb\sim0.3$ for $\Nc=3$, and its successive terms become equal in size for $\CA\Lb\simeq1.2$--$1.6$.
We return to this point in the next section, where our results are confronted with existing fixed-order and all-orders calculations.

\section{Comparison with existing results}
\label{sec:Comparison}

\subsection{Fixed-order results at large \texorpdfstring{$N_c$}{Nc}}
\label{sec:Comparison_LargeNc}

Now that all the finite-$\Nc$ coefficients are known through six loops, their large-$\Nc$ limit can be checked against the perturbative solution of the BMS equation \cite{Banfi:2002hw}. That solution was constructed up to five loops by SZ \cite{Schwartz:2014wha} and later pushed to twelve loops by Caron-Huot \cite{Caron-Huot:2015bja, 12loop}. The large-$\Nc$ limit of our result is obtained by setting $\CF\to\CA/2=\Nc/2$, i.e., $\eps\to0$. Expanding eq.~\eqref{eq:SNG_exp} in this limit we get, up to six loops:
\begin{align}\label{eq:SNG_largeNc}
 \S^\NG &= 1-\frac{\pi^2}{24}\,\Lh^2+\frac{\zeta_3}{12}\,\Lh^3+\frac{\pi^4}{34560}\,\Lh^4+\left(-\frac{\pi^2\zeta_3}{288}+\frac{\alpha_5\,\zeta_5}{240}\right)\Lh^5\,+\notag\\
 &\quad+\left(\frac{19\,\pi^6}{829440}+\frac{\zeta_3^2}{288}-\frac{\alpha_6\,\zeta_6}{1440}\right)\Lh^6+\mathcal{O}\big(\Lh^7\big)\,,
\end{align}
where $\Lh=\Nc\Lb$ and we have used $\zeta_2=\pi^2/6$ and $\zeta_4=\pi^4/90$. The corresponding expansion of the solution of the BMS equation is \cite{Schwartz:2014wha, 12loop}:
\begin{align}\label{eq:SNG_BMS}
 \S^\NG_{\rm BMS} &= 1-\frac{\pi^2}{24}\,\Lh^2+\frac{\zeta_3}{12}\,\Lh^3+\frac{\pi^4}{34560}\,\Lh^4+\left(-\frac{\pi^2\zeta_3}{360}+\frac{17}{480}\,\zeta_5\right)\Lh^5\,+\notag\\
 &\quad+\left(-\frac{331\,\pi^6}{65318400}+\frac{\zeta_3^2}{1440}\right)\Lh^6+\mathcal{O}\big(\Lh^7\big)\,.
\end{align}
Up to four loops the two expansions are identical, as already shown in ref.~\cite{Khelifa-Kerfa:2015mma}. They also agree at five and six loops provided that
\begin{align}\label{eq:alpha56}
 \alpha_5\,\zeta_5 = \frac{17}{2}\,\zeta_5+\zeta_2\zeta_3\simeq10.7912\,,\qquad\qquad
 \alpha_6\,\zeta_6 = \frac{51163}{1344}\,\zeta_6+4\,\zeta_3^2\simeq44.5077\,.
\end{align}
Our explicit integrations of section~\ref{sec:NGLs} gave $\alpha_5\,\zeta_5=\aFiveSum$ and $\alpha_6\,\zeta_6=\aSixSum$ (tables~\ref{tab:S5} and \ref{tab:S6}), which are consistent with these values within the numerical errors. Since the two sets of results were obtained by entirely independent methods, an evolution equation on the one hand and the direct integration of the squared amplitudes on the other, this agreement is a stringent test of the five- and six-loop squared amplitudes, of the decomposition of the phase space into finite parts, and of the numerical integrations. Given that the finite-$\Nc$ coefficients $\beta_5$, $\beta_6$ and $\gamma_6$ are computed from the very same squared amplitudes, phase-space parts and programs, we are confident about their values too. In fact, they are obtained with a much better numerical accuracy than the large-$\Nc$ coefficients, since the corresponding integrands are better behaved. Notice, in this regard, that the values of the first proper finite-$\Nc$ coefficient at four loops and of the coefficient $\gamma_6$ at six loops, which are known analytically, are both accurately reproduced by the same numerical programs.

\begin{table}[t]
\centering
\renewcommand{\arraystretch}{1.15}
\begin{tabular}{crrr}
\toprule
$n$ & $\cS_n$ (large $\Nc$) & $\cS_n$ ($\Nc=3$) & finite-$\Nc$ correction\\
\midrule
$2$ & $1.6449$ & $1.6449$ & $0$\\
$3$ & $1.2021$ & $1.2021$ & $0$\\
$4$ & $3.9234$ & $3.8633$ & $-1.5\%$\\
$5$ & $10.791$ & $11.91951(23)$ & $+10.5\%$\\
$6$ & $44.508$ & $55.7349(38)$ & $+25.2\%$\\
$7$ & $205.61$ & -- & --\\
$8$ & $1067.6$ & -- & --\\
$9$ & $5947$ & -- & --\\
$10$ & $33125$ & -- & --\\
$11$ & $1.6028\times10^{5}$ & -- & --\\
$12$ & $2.4690\times10^{5}$ & -- & --\\
\bottomrule
\end{tabular}
\caption{The coefficients $\cS_n$ of the exponent of the NGLs factor, eq.~\eqref{eq:SNG_Sn}. The second column is the large-$\Nc$ value ($\eps=0$): it is given by eq.~\eqref{eq:Sn} for $n\leq6$ and is deduced, for $n\geq7$, from the twelve-loop series of ref.~\cite{12loop} by taking the logarithm of the latter. The third column is our finite-$\Nc$ result for $\Nc=3$ ($\eps=-1/18$), and the last column is the relative difference between the two.}
\label{tab:Sn}
\end{table}

The finite-$\Nc$ calculation also assesses how good the large-$\Nc$ approximation is, since the terms that it discards are now known explicitly. At two and three loops nothing is lost \cite{Khelifa-Kerfa:2015mma}: the full result follows from the large-$\Nc$ one by the substitutions $\Nc^2\to2\,\CF\CA$ and $\Nc^3\to2\,\CF\CAsq$. This ceases to be the case at four loops, where a proper finite-$\Nc$ correction appears and lowers the coefficient $\cS_4$ by $1.5\%$. The results of the present paper show that such proper corrections become increasingly important at higher loops (see table~\ref{tab:Sn}). They amount to about $+\finiteFive\%$ at five loops and $+\finiteSix\%$ at six loops. The formal suppression factor $\eps=-1/2\Nc^2$ is, in other words, compensated for by the large values of the coefficients that multiply it: $\beta_n/\alpha_n\simeq0.28$, $\ratioFive$ and $\ratioSix$ for $n=4$, $5$ and $6$, respectively. The mere restoration of the full colour factor $\CF\CA^{\!\!\! n-1}$ in the large-$\Nc$ coefficients of NGLs is therefore not a good approximation to the finite-$\Nc$ coefficients beyond four loops. This does not imply, however, that the finite-$\Nc$ corrections have a sizeable impact on the resummed distribution in the region where the fixed-order expansion is reliable, as will be seen below.

\subsection{All-orders results at large- and finite-\texorpdfstring{$N_c$}{Nc}}
\label{sec:Comparison_AllOrders}

The resummed exponential form was compared in ref.~\cite{Khelifa-Kerfa:2015mma} to the all-orders large-$\Nc$ parametrisation of Dasgupta and Salam (DS) \cite{Dasgupta:2001sh}, since the numerical solution of the finite-$\Nc$ Weigert equation \cite{Weigert:2003mm, Hatta:2013iba} for the hemisphere mass distribution was not available at the time. The latter has since been reported by Hagiwara, Hatta and Ueda (HHU) for $\Nc=3$ \cite{Hagiwara:2015bia}, and we are now in a position to carry out the comparison both at large and finite $\Nc$.

All-orders results are customarily presented as functions of the evolution parameter $t$ \cite{Dasgupta:2001sh}, in which the running of the coupling is included:
\begin{align}\label{eq:t}
 t = \frac{1}{2\pi}\int_{e^{-L}}^1\frac{\d x}{x}\,\as(Q\,x) = \frac{1}{4\pi\beta_0}\ln\frac{1}{1-2\,\beta_0\,\as\,L}\,,
\end{align}
with $\beta_0$ the first coefficient of the QCD $\beta$ function. For a fixed coupling this reduces to $t=\as L/2\pi=\Lb/2$, and replacing $\Lb$ by $2\,t$ in eq.~\eqref{eq:SNG_Sn} gives
\begin{align}\label{eq:SNG_t}
 \S^\NG(t) = \exp\left[-\frac{\CF}{\CA}\sum_{n=2}^{6}\frac{1}{n!}\,\cS_n\left(-2\,\CA\,t\right)^n+\mathcal{O}(t^7)\right],
\end{align}
with the coefficients $\cS_n$ given in eq.~\eqref{eq:Sn}. This expression is compared (a) at large $\Nc$ (i.e., $\CF=\CA/2$ and $\eps=0$) with the DS parametrisation, which is a fit to the output of the MC program of ref.~\cite{Dasgupta:2001sh},
\begin{align}\label{eq:DS}
 \S^\NG_{\rm DS}(t) = \exp\left[-\CF\CA\,\frac{\pi^2}{3}\,\frac{1+(0.85\,\CA\,t)^2}{1+(0.86\,\CA\,t)^{1.33}}\;t^2\right],
\end{align}
as well as with the twelve-loop result of ref.~\cite{12loop} (with the coefficients $\cS_n$ of table~\ref{tab:Sn} in the exponent), and (b) at finite $\Nc$ with the numerical results of HHU \cite{Hagiwara:2015bia}, denoted $\S^\NG_{\rm HHU}$.

\begin{figure}[t]
\centering
\includegraphics[width=\textwidth]{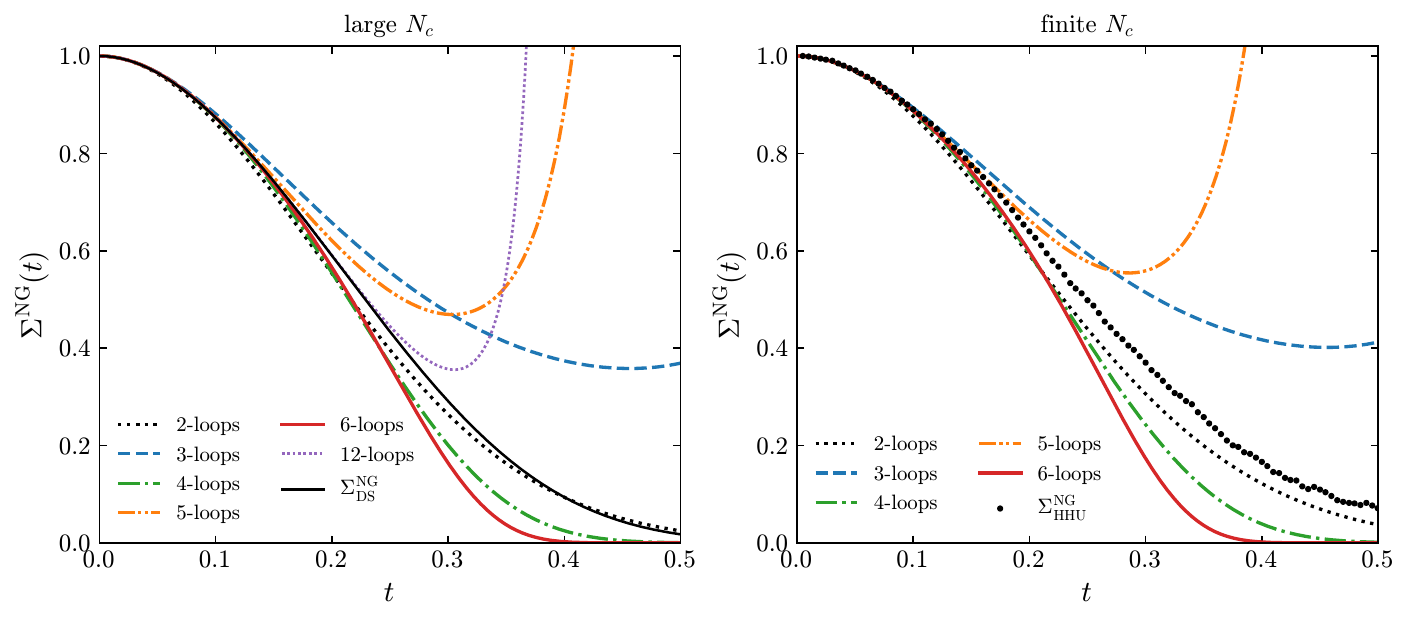}
\caption{The NGLs factor $\S^\NG(t)$ with the exponent truncated at two to six loops, in the large-$\Nc$ limit (left panel) and at finite-$\Nc$ (right panel), together with the all-orders results of DS \cite{Dasgupta:2001sh} and HHU \cite{Hagiwara:2015bia}, respectively. The twelve-loop large-$\Nc$ result is also shown in the left panel.}
\label{fig:SNG_t}
\end{figure}

\begin{figure}[t]
\centering
\includegraphics[width=\textwidth]{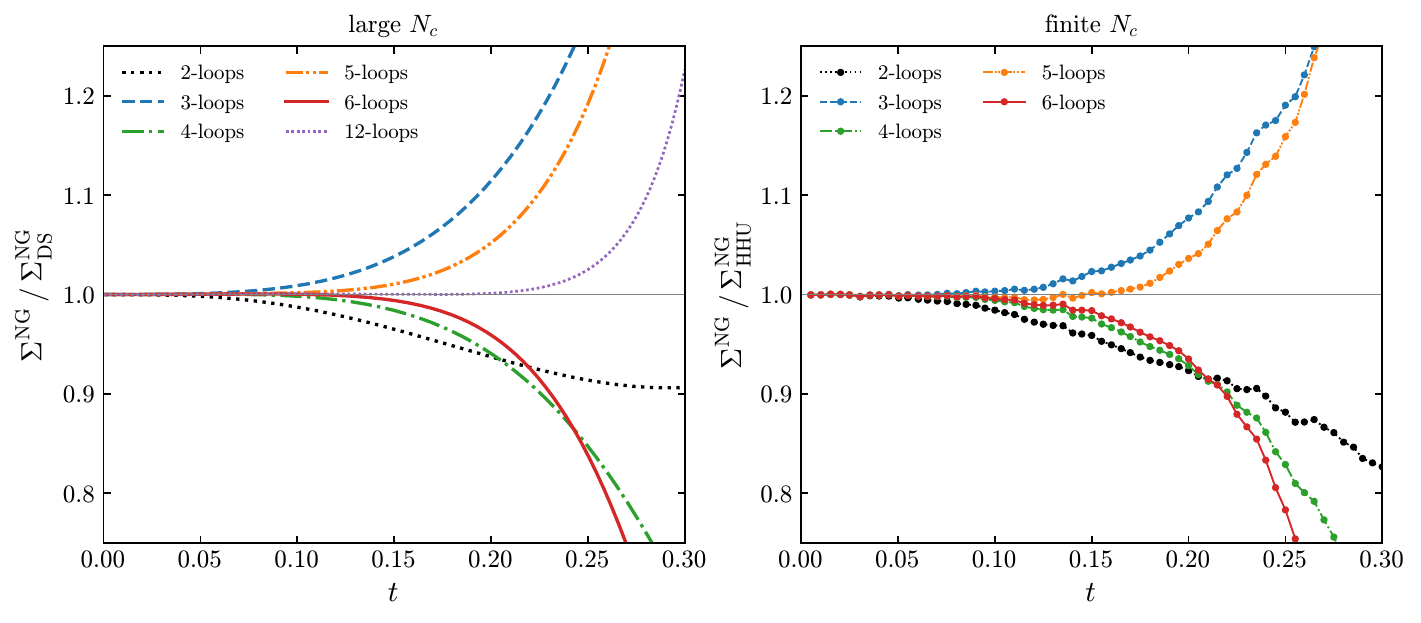}
\caption{The ratios $\S^\NG/\S^\NG_{\rm DS}$ in the large-$\Nc$ limit (left panel) and $\S^\NG/\S^\NG_{\rm HHU}$ at finite-$\Nc$ (right panel), for the truncations of figure~\ref{fig:SNG_t}.}
\label{fig:ratio_all_orders}
\end{figure}

\begin{figure}[t]
\centering
\includegraphics[width=\textwidth]{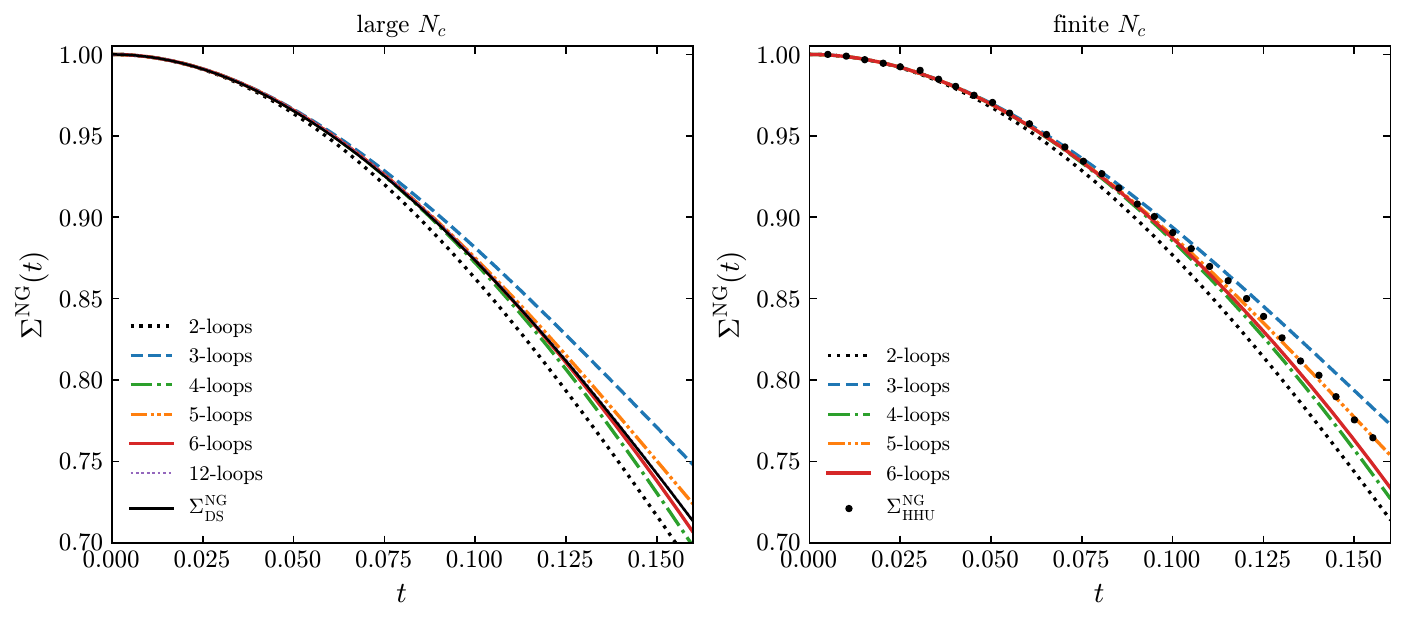}
\caption{Same as figure~\ref{fig:SNG_t}, restricted to the region $0\leq t\leq0.16$.}
\label{fig:small_t}
\end{figure}

Figure~\ref{fig:SNG_t} displays eq.~\eqref{eq:SNG_t}, truncated at successive orders, together with the all-orders results in the range $0\leq t\leq0.5$, in the large-$\Nc$ limit (left) and at finite-$\Nc$ (right). To put this range into perspective, for a fixed coupling $\as\sim0.1$ the value $t=0.3$ already corresponds to $L\simeq19$, i.e., $\rho\sim10^{-8}$, well beyond what is needed in practice. The ratios to the all-orders results are shown in figure~\ref{fig:ratio_all_orders}, and the region of small $t$ is magnified in figure~\ref{fig:small_t}. Several observations can be made. Firstly, the pattern observed up to four loops in ref.~\cite{Khelifa-Kerfa:2015mma} carries on at five and six loops. For large values of $t$ the truncated series alternately overshoots (odd loops) and undershoots (even loops) the all-orders result. Over the whole range of $t$ the curve that follows the latter most closely is still the two-loop one, $\exp\left(\S^\NG_2\right)$. Secondly, at small $t$ the interval in which the truncated exponent reproduces the all-orders result widens steadily as the loop order increases. Demanding, for definiteness, that the two agree to better than $1\%$ we find at large $\Nc$ the intervals $0\leq t\lesssim0.09$ at two loops, $0.10$ at three loops, $0.14$ at four loops, $0.15$ at five loops and $0.16$ at six loops. The expectation of ref.~\cite{Khelifa-Kerfa:2015mma}, namely that each further term in the exponent enlarges the region of agreement, is thus confirmed.

Thirdly, the said increase is, however, slow. Even with the twelve-loop large-$\Nc$ coefficients in the exponent the interval of overlapping (to better than $1\%$) only extends to $t\simeq0.23$. This is in line with the analysis of ref.~\cite{Larkoski:2016zzc}, where it was shown that the fixed-order expansion of the solution to the BMS equation has a finite radius of convergence, due to a singularity located at negative values of the logarithm, $\Lh\simeq-1$. This corresponds to $t\simeq-1/(2\Nc)$, i.e., to a radius of convergence $|t|\simeq0.17$ for $\Nc=3$, and is consistent with the behaviour of the coefficients $\cS_n$ noted at the end of section~\ref{sec:Exponentiation} and in table~\ref{tab:Sn}. The same singularity shows up explicitly in the part of the series that has a single gluon outside the measured hemisphere, which is summed in closed form in appendix~\ref{app:Zeta}. The exponentiated form seems to perform slightly better than this estimate, but it is clear that no finite number of terms in the exponent of eq.~\eqref{eq:SNG_Sn} would cover the whole phenomenologically relevant range of $t$.

Fourthly, at finite $\Nc$ our six-loop result agrees with the all-orders result of HHU to better than $1\%$ for $t\lesssim0.12$, and to better than $2\%$ for $t\lesssim0.15$, as may be seen from figures~\ref{fig:ratio_all_orders} and \ref{fig:small_t}. We note that the HHU points lie slightly, but systematically, above our curves in the region where the latter have converged. At $t=0.1$, for instance, the five- and six-loop truncations differ from each other by less than $0.2\%$, while they are below the HHU point by $0.2\%$ and $0.4\%$, respectively.
The same offset (about $0.4\%$ at $t=0.1$) is present in the parametrisation given in ref.~\cite{Hagiwara:2015bia}, and may be within the uncertainties of the numerical simulation reported therein. It results in the odd-loop truncations, which overshoot the all-orders result, appearing closer to the data over a wider range of $t$.

\begin{figure}[t]
\centering
\includegraphics[width=\textwidth]{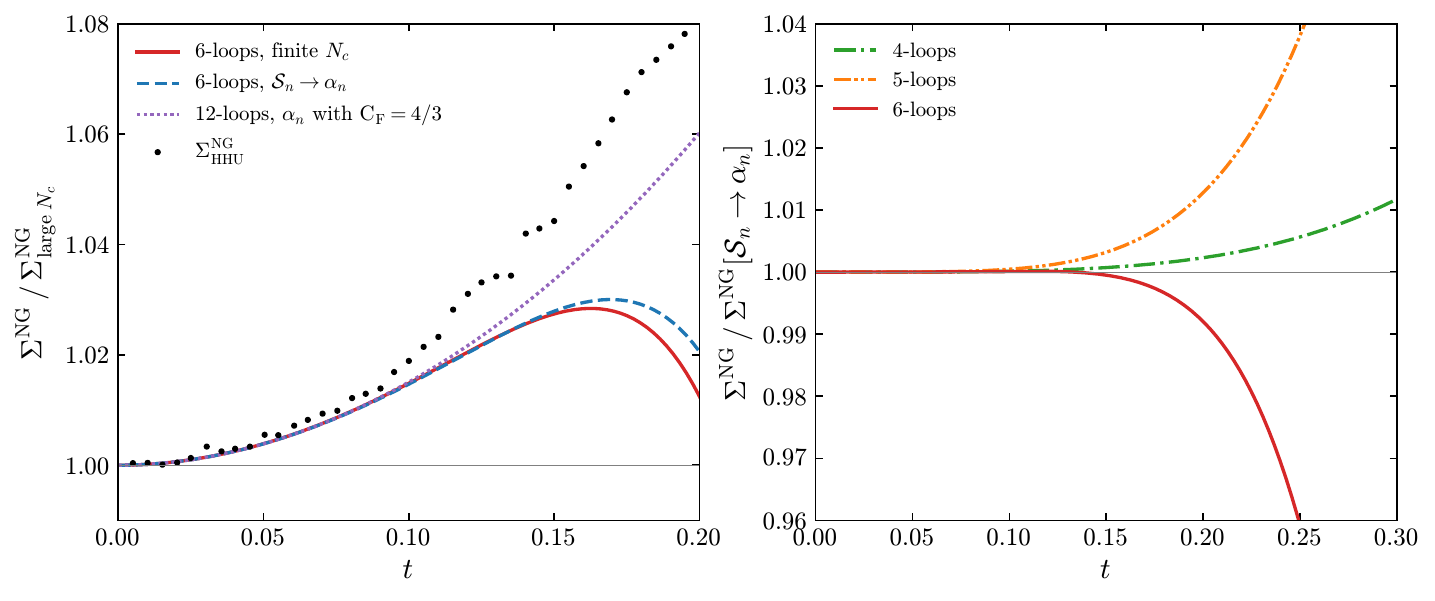}
\caption{Impact of the finite-$\Nc$ corrections. Left: ratio of the NGLs factor at $\Nc=3$ to its strict large-$\Nc$ limit ($\CF\to\CA/2$, twelve-loop coefficients of ref.~\cite{12loop}). Shown are our six-loop result, the same result without the proper finite-$\Nc$ corrections ($\cS_n\to\cS_n|_{\eps=0}$), the twelve-loop result with the full colour factor $\CF\CA^{\!\!\! n-1}$ restored, and the all-orders result of HHU. Right: ratio of our result to that obtained without the proper finite-$\Nc$ corrections, for truncations at four, five and six loops.}
\label{fig:finite_vs_large}
\end{figure}

Finally, we address the impact of the finite-$\Nc$ corrections on the resummed distribution in figure~\ref{fig:finite_vs_large}. Relative to the strict large-$\Nc$ limit, the finite-$\Nc$ NGLs factor is larger by about $1.5\%$ at $t=0.1$ and $2.7\%$ at $t=0.15$ (left plot). As expected, most of this difference simply reflects the use of $\CF=4/3$ instead of $\CF=\CA/2=3/2$ in the overall factor of the exponent. The proper finite-$\Nc$ corrections, i.e., those that are not accounted for by the mere restoration of the colour factor $\CF\CA^{\!\!\! n-1}$, have a much smaller impact (right plot). They change the NGLs factor by less than $0.1\%$ for $t\leq0.1$ and by at most $0.3\%$ at $t=0.15$. For larger values of $t$ their effect grows quickly (reaching the percent level at $t\simeq0.2$) and changes sign between five and six loops, but in this region the fixed-order expansion is no longer reliable. Therefore, despite the large size of the proper finite-$\Nc$ corrections to the individual coefficients (table~\ref{tab:Sn}), the NGLs factor at finite $\Nc$ is well approximated, in the region where the six-loop expansion is valid, by the large-$\Nc$ coefficients supplemented with the full colour factors. This corroborates, by means of an explicit fixed-order calculation, the conclusion reached in refs.~\cite{Hatta:2013iba, Hagiwara:2015bia} that the genuine finite-$\Nc$ effects on the hemisphere mass distribution are numerically small.

\begin{figure}[t]
	\centering
	\includegraphics[width=\textwidth]{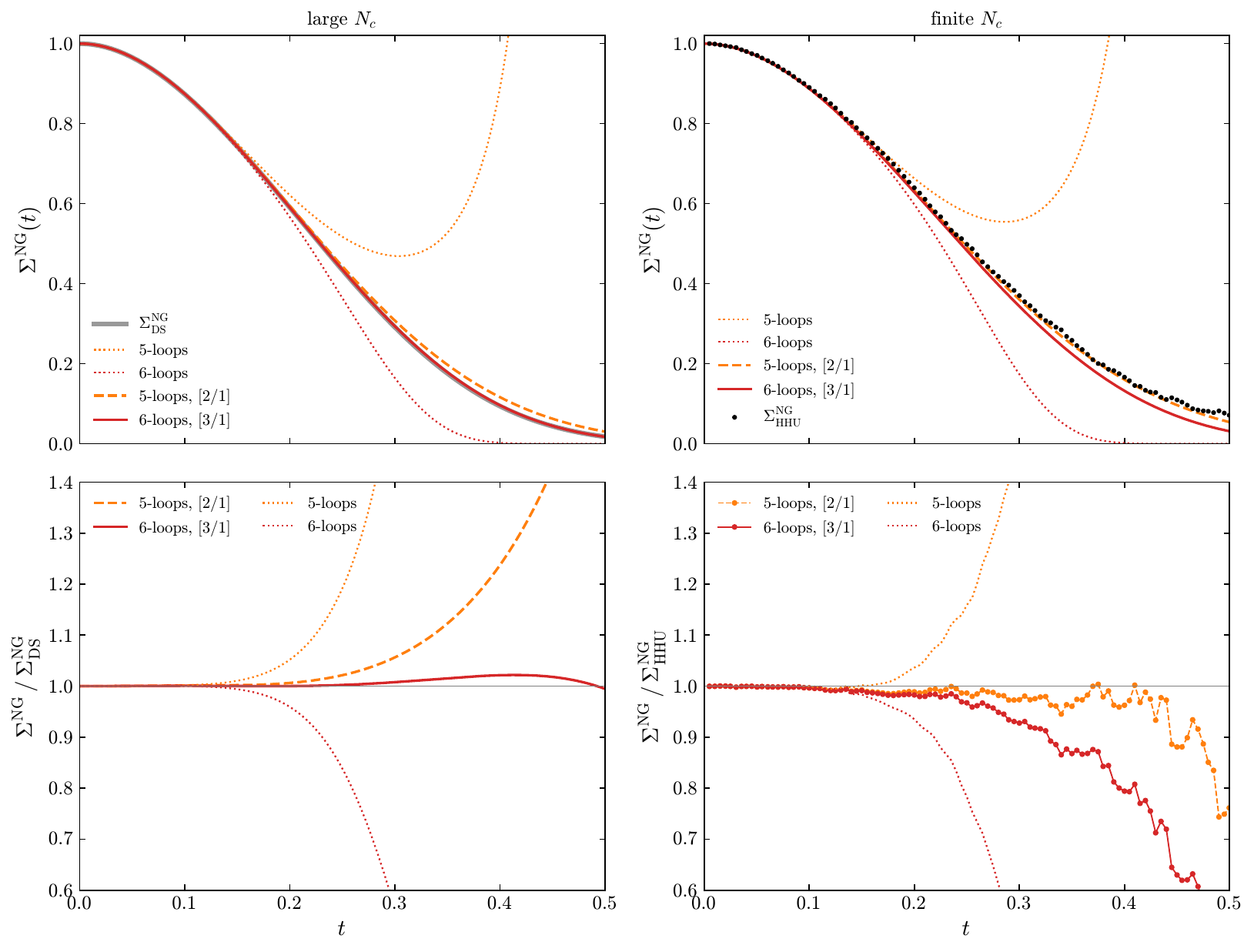}
	\caption{The NGLs factor with the series in the exponent replaced by its Pad\'e approximants $[2/1]$ (five loops) and $[3/1]$ (six loops), in the large-$\Nc$ limit (left) and for $\Nc=3$ (right). Upper plots: comparison with the plain five- and six-loop truncations and with the all-orders results of DS (large $\Nc$) and HHU (finite $\Nc$). Lower plots: ratios to the latter.}
	\label{fig:pade}
\end{figure}

As a last remark, we point out that the range of validity of our result may be extended well beyond the above-mentioned intervals by a simple resummation of the series in the exponent. Factoring out the leading term, the exponent of eq.~\eqref{eq:SNG_t} may be written as
\begin{align}\label{eq:exp_poly}
	\ln\S^\NG(t) = t^2\sum_{k=0}^{4}d_k\,t^k\,,\qquad\qquad d_k = -\frac{\CF}{\CA}\,\frac{\left(-2\,\CA\right)^{k+2}}{(k+2)!}\,\cS_{k+2}\,,
\end{align}
and the polynomial of degree four in $t$ may be replaced by its Pad\'e approximant. We use the approximants $[L/1]$, which are built from the first $L+2$ coefficients $d_0,\dots,d_{L+1}$:
\begin{align}\label{eq:pade}
	[L/1](t) = \frac{\sum_{i=0}^{L}p_i\,t^i}{1+q\,t}\,,\qquad q=-\frac{d_{L+1}}{d_L}\,,\qquad p_0=d_0\,,\qquad p_i=d_i+q\,d_{i-1}\quad(i=1,\dots,L)\,,
\end{align}
so that the expansion of $[L/1](t)$ in powers of $t$ reproduces $d_0,\dots,d_{L+1}$. Equivalently,
\begin{align}\label{eq:pade_geo}
	[L/1](t) = \sum_{k=0}^{L-1}d_k\,t^k+\frac{d_L\,t^L}{1-\left(d_{L+1}/d_L\right)t}\,,
\end{align}
i.e., the first $L$ terms of the polynomial are kept and the remainder is summed as a geometric series whose ratio is that of the last two coefficients. Since the latter alternate in sign, the single pole of these approximants, located at $t=d_L/d_{L+1}$, lies at negative values of $t$, outside the physical region. Approximants with more poles are less suitable (the $[2/2]$ one, for instance, has a pole at $t\simeq0.27$ for $\Nc=3$). In figure~\ref{fig:pade} we show the result of replacing the polynomial in eq.~\eqref{eq:exp_poly} by the $[2/1]$ approximant, built from the coefficients up to five loops, and by the $[3/1]$ approximant, built from the coefficients up to six loops, both at large and finite $\Nc$. At large $\Nc$, where the DS parametrisation provides an accurate reference, the six-loop $[3/1]$ approximant reproduces the latter to better than $1\%$ up to $t\simeq0.3$, and to about $2\%$ over the whole range $t\leq0.5$, while the five-loop $[2/1]$ approximant departs from it by about $6\%$ at $t=0.3$. At finite $\Nc$ both approximants agree with the all-orders result of HHU to within about $3\%$ up to $t\simeq0.25$, whereas at this value of $t$ the plain five- and six-loop truncations are off by about $16\%$ and $22\%$, respectively. For larger values of $t$ the two approximants depart from each other (by about $5\%$ at $t=0.3$), and their difference may be regarded as an estimate of the uncertainty of the procedure.

\section{Conclusions}
\label{sec:Conclusions}

We have computed the leading NGLs at finite $\Nc$ in the hemisphere mass distribution of $e^+e^-\to$ di-jet events at five and six loops, thereby extending the four-loop results of ref.~\cite{Khelifa-Kerfa:2015mma} by two orders. The method is unchanged, namely, the eikonal squared-amplitudes for soft, strongly energy-ordered gluons, which suffice at single-logarithmic accuracy, are integrated over the region of phase space that the measurement operator leaves uncancelled.

The eikonal squared-amplitudes at five and six loops, for all real/virtual configurations of the gluons, were obtained with the \EikAmp\ program \cite{EikAmp}. We have shown that their irreducible parts assume a much simpler form when expressed in terms of the $X$-channel function, which is nothing but the difference of two two-loop antenna functions and which generalises the $t$- and $u$-channel functions first encountered at four loops \cite{Delenda:2015tbo}. In particular, the ``monster'' finite-$\Nc$ terms that prevented the completion of the five-loop calculation in ref.~\cite{Khelifa-Kerfa:2015mma} have been brought to forms suitable for integration, and compact expressions were presented for the simplest of them.

Having these squared amplitudes, we computed the irreducible NGLs contributions at five and six loops. The splitting of the phase space into finite parts, in which only gluons outside the measured hemisphere act as emitters, was shown to generalise to these orders (and, in fact, to any order). Half of the parts at a given order descend from the parts of the previous order, and the part with a single gluon outside the measured hemisphere was obtained at any order, and its sum over all orders coincides with the one-dressed-gluon approximation of ref.~\cite{Larkoski:2015zka}. The integrations over the directions of the gluons inside the measured hemisphere were carried out analytically, and the remaining ones analytically whenever possible and numerically otherwise. The results confirm that NGLs exponentiate through six loops, and that the colour structure of the exponent at each order is that conjectured in our previous work. The five-loop coefficients $\alpha$ and $\beta$ that were left undetermined in ref.~\cite{Khelifa-Kerfa:2015mma} are now known  and the value of $\beta$ turned out to be very different from the simple guess made therein.

Comparisons to the large-$\Nc$ results obtained from the BMS equation confirmed our findings in the latter limit up to six loops. The proper finite-$\Nc$ corrections to the NGLs coefficients, which are absent at two and three loops and amount to $1.5\%$ at four loops, were found to be as large as $\finiteFive\%$ and $\finiteSix\%$ at five and six loops, respectively. We then compared our resummed exponential form to the all-orders numerical results at large and finite-$\Nc$. The interval of the evolution parameter $t$ over which the fixed-order result reproduces the all-orders one increases with each additional loop order, reaching $t\sim0.15$ at six loops. In this region the impact of the proper finite-$\Nc$ corrections on the distribution is at the per-mille level. This increase is nonetheless slow, in accordance with the finite radius of convergence of the fixed-order expansion \cite{Larkoski:2016zzc}, which implies that a different organisation of the series is required in order to cover the whole phenomenologically relevant range of $t$.
A first step in this direction is provided by a simple Pad\'e resummation of the series in the exponent. The $[L/1]$ approximants, whose single pole lies at negative values of $t$, agree with the all-orders result to within about $3\%$ up to $t\simeq0.25$ at finite $\Nc$, and at large $\Nc$ the six-loop approximant agrees with the parametrisation of ref.~\cite{Dasgupta:2001sh} to better than $1\%$ up to $t\simeq0.3$. The plain truncations, in contrast, fail beyond $t\simeq0.15$.

The methods developed in this paper and in ref.~\cite{EikAmp}, namely the systematic computation of eikonal squared-amplitudes at finite $\Nc$ in terms of the $X$-channel function and the reduction of the phase space integrals to finite parts with a small number of emitters, are not restricted to six loops, nor to the hemisphere mass observable. According to eq.~\eqref{eq:Sn_general}, no new colour structure is expected at seven loops, and the next one, $\mathrm{C_F^4}\,\CAfour$, should first appear at eight loops. We hope to report on higher loops, as well as on other non-global observables and processes in the near future.

\acknowledgments

The author is grateful to Simon Caron-Huot for providing the twelve-loop expansion of the solution to the BMS equation, and to Yoshikazu Hagiwara, Yoshitaka Hatta and Takahiro Ueda for providing the numerical results of ref.~\cite{Hagiwara:2015bia}.

\appendix
\section{Angular integrations}
\label{app:AngInt}

In this appendix we present the azimuthal and rapidity integrations that are needed for the calculations of section~\ref{sec:NGLs}. They extend those of appendix A of ref.~\cite{Khelifa-Kerfa:2015mma}.

\subsection{Integrating out gluons inside the measured hemisphere}

Following refs.~\cite{Schwartz:2014wha, Khelifa-Kerfa:2015mma} we define the angular functions:
\begin{align}\label{eq:angfun}
 (ij) = \cosh(\eta_i-\eta_j)-\cos(\phi_i-\phi_j)\,,\qquad\qquad \langle ij\rangle = \frac{(ij)}{2\sinh\eta_i\,\sinh\eta_j}\,.
\end{align}
The basic antennae, for the emission of a gluon $k_n$, are expressed as (using the four-momenta in \eqref{eq:kinematics}):
\begin{align}\label{eq:w_explicit}
 w^n_{ab} = 2\,,\qquad w^n_{ai}=\frac{e^{-\eta_i+\eta_n}}{(in)}\,,\qquad w^n_{ib}=\frac{e^{\eta_i-\eta_n}}{(in)}\,,\qquad w^n_{ij}=\frac{(ij)}{(in)(jn)}\,.
\end{align}
In the case where gluon $k_n$ is inside the measured hemisphere ($\eta_n>0$) and the gluons $k_i$ and $k_j$ are outside it ($\eta_i<0$ and $\eta_j<0$), the integration over the direction of $k_n$ yields \cite{Schwartz:2014wha, Khelifa-Kerfa:2015mma}:
\begin{subequations}\label{eq:w_in}
\begin{align}
 \int_\inn w^n_{ij} &= \ln\left(1+\langle ij\rangle\right)=\ln\frac{\cosh(\eta_i+\eta_j)-\cos(\phi_i-\phi_j)}{2\sinh\eta_i\,\sinh\eta_j}\,,\\
 \int_\inn w^n_{ib} &= -\ln\left(1-e^{2\eta_i}\right)\equiv\lambda_i\,,\\
 \int_\inn w^n_{ai} &= 2\,\eta_{\max}+\lambda_i\,,\qquad\qquad \int_\inn w^n_{ab}=2\,\eta_{\max}\,,
\end{align}
\end{subequations}
where we have introduced the short-hand notation
\begin{align}\label{eq:int_in}
 \int_\inn\equiv\int_0^{\eta_{\max}}\d\eta_n\int_0^{2\pi}\frac{\d\phi_n}{2\pi}\,,
\end{align}
and $\eta_{\max}\to\infty$ is a rapidity cutoff that regularises the collinear singularity along the direction of the quark, which lies inside the measured hemisphere. The cutoff cancels out in all antenna functions, since the latter are free of collinear singularities along the directions of the (non-emitting) hard legs. For instance, for the two-loop antennae one has (eqs.~(A.6) of ref.~\cite{Khelifa-Kerfa:2015mma}):
\begin{align}\label{eq:Ain}
 \int_\inn\cAb^{in}_{ab} = 2\,\lambda_i\,,\qquad\qquad
 \int_\inn\cAb^{in}_{aj}=\int_\inn\cAb^{in}_{jb} = \lambda_i-\lambda_j+\ln\left(1+\langle ij\rangle\right).
\end{align}

Consider now the $X$-channel functions \eqref{eq:TUD} for the system formed by the quark, the anti-quark and two gluons $k_i$ and $k_j$ that are outside the measured hemisphere. From eqs.~\eqref{eq:w_in} we find the remarkably simple results:
\begin{align}\label{eq:TUD_in}
 \int_\inn T^{ij}_{ab}(n) = \int_\inn U^{ij}_{ab}(n) = -\sfX_{ij}\,,\qquad\qquad \int_\inn\left[T^{ij}_{ab}(n)-U^{ij}_{ab}(n)\right]=0\,,
\end{align}
where
\begin{align}\label{eq:sfX}
 \sfX_{ij} \equiv \lambda_i+\lambda_j-\ln\left(1+\langle ij\rangle\right) = -\ln\left[1-2\,e^{\eta_i+\eta_j}\cos(\phi_i-\phi_j)+e^{2(\eta_i+\eta_j)}\right].
\end{align}
That is, the function $\Delta_n=T_n-U_n$ integrates to zero, and the $t$- and $u$-channel functions both integrate to (minus) a single function. Similarly, for the functions \eqref{eq:PPp} one has
\begin{align}\label{eq:P_in}
 \int_\inn P_n = \int_\inn P'_n = \lambda_1+\lambda_2-\frac{1}{2}\,\sfX_{12}\,.
\end{align}
The function $\sfX_{ij}$ may be written as $-\ln|1-z_{ij}|^2$, with $z_{ij}=e^{\eta_i+\eta_j+i(\phi_i-\phi_j)}$ and $|z_{ij}|<1$. It therefore admits the following Fourier expansion, which, together with that of $\lambda_i$, renders the remaining integrations over the gluons outside the measured hemisphere straightforward:
\begin{align}\label{eq:Fourier}
 \sfX_{ij} = 2\sum_{n=1}^\infty\frac{e^{n(\eta_i+\eta_j)}}{n}\,\cos\left[n(\phi_i-\phi_j)\right],\qquad\qquad \lambda_i=\sum_{n=1}^\infty\frac{e^{2n\eta_i}}{n}\,.
\end{align}

\subsection{Finite-\texorpdfstring{$N_c$}{Nc} contributions with two gluons outside the measured hemisphere}

Let $k_1$ and $k_j$ be the two gluons that are outside the measured hemisphere, and define the average
\begin{align}\label{eq:avg}
 \big\langle f\big\rangle \equiv \int_{-\infty}^0\d\eta_1\int_{-\infty}^0\d\eta_j\int_0^{2\pi}\frac{\d\phi_1}{2\pi}\int_0^{2\pi}\frac{\d\phi_j}{2\pi}\;f\,.
\end{align}
Using the expansions \eqref{eq:Fourier} all the averages that we need reduce to Euler sums involving the harmonic numbers $H_n=\sum_{k=1}^n1/k$ and $H^{(2)}_n=\sum_{k=1}^n1/k^2$. With $\sfX\equiv\sfX_{1j}$ we find:
\begin{subequations}\label{eq:basic}
\begin{align}
 \big\langle\sfX^2\big\rangle &= \frac{1}{2}\sum_{n=1}^\infty\frac{1}{n^4}=\frac{\zeta_4}{2}\,,\\
 \big\langle\lambda_1\,\sfX^2\big\rangle &= \frac{1}{2}\sum_{n=1}^\infty\frac{H_n}{n^4}=\frac{3}{2}\,\zeta_5-\frac{1}{2}\,\zeta_2\zeta_3\,,\\
 \big\langle\sfX^3\big\rangle &= 3\sum_{n=1}^\infty\frac{H_{n-1}}{n^4}=6\,\zeta_5-3\,\zeta_2\zeta_3\,,\\
 \big\langle\lambda_1^2\,\sfX^2\big\rangle &= \sum_{n=1}^\infty\frac{H_{n-1}}{n}\left[\frac{\zeta_3}{n}-\frac{\zeta_2}{n^2}+\frac{H_n}{n^3}\right]=\frac{89}{48}\,\zeta_6-\frac{1}{2}\,\zeta_3^2\,,\\
 \big\langle\lambda_1\lambda_j\,\sfX^2\big\rangle &= \frac{1}{2}\sum_{n=1}^\infty\frac{H_n^2}{n^4}=\frac{97}{48}\,\zeta_6-\zeta_3^2\,,\\
 \big\langle\lambda_1\,\sfX^3\big\rangle &= 3\sum_{n=1}^\infty\frac{H_{n-1}H_n}{n^4}=\frac{55}{8}\,\zeta_6-\frac{9}{2}\,\zeta_3^2\,,\\
 \big\langle\sfX^4\big\rangle &= \sum_{n=1}^\infty\frac{12\,H_{n-1}^2-6\,H^{(2)}_{n-1}}{n^4}=\frac{53}{2}\,\zeta_6-18\,\zeta_3^2\,,
\end{align}
\end{subequations}
where we have made use of the well-known Euler sums $\sum_nH_n/n^4=3\zeta_5-\zeta_2\zeta_3$, $\sum_nH_n/n^5=\frac{7}{4}\zeta_6-\frac{1}{2}\zeta_3^2$, $\sum_nH_n^2/n^4=\frac{97}{24}\zeta_6-2\zeta_3^2$ and $\sum_nH^{(2)}_n/n^4=\zeta_3^2-\frac{1}{3}\zeta_6$. The averages are symmetric under the interchange $\lambda_1\leftrightarrow\lambda_j$.

The finite-$\Nc$ contributions of the parts with two gluons outside the measured hemisphere then follow straightforwardly. At four loops the only such part with a finite-$\Nc$ contribution is that for which gluons $k_1$ and $k_2$ are outside $\mathcal{H}_R$. Its finite-$\Nc$ integrand is $-\frac{1}{4}\,\CF\CAsq\left(\CF-\CA/2\right)\bA^{1234}_{ab}$, and from eqs.~\eqref{eq:boldA} and \eqref{eq:TUD_in}, together with $\kappa_{\U}+\kappa_{\T}=w^2_{ab}=2$, we have $\int_\inn\bA^{1234}_{ab}=-8\,\sfX_{12}^2$, where the integration is over the directions of both gluons $k_3$ and $k_4$. Hence the corresponding contribution to $S_4$ is $-2\,\CF\CAsq\left(\CF-\CA/2\right)\langle\sfX^2\rangle=-\CF\CAsq\left(\CF-\CA/2\right)\zeta_4$, which is the result of ref.~\cite{Khelifa-Kerfa:2015mma} (eqs.~\eqref{eq:NG234}) derived here in a much simpler way.

At five loops we similarly find, from eqs.~\eqref{eq:G5}, \eqref{eq:F5}, \eqref{eq:TUD_in} and \eqref{eq:P_in}, that $F_{\scriptscriptstyle\Delta}$ integrates to zero and
\begin{align}\label{eq:G5_in}
 \int_\inn\cG^{\R\R\V\V\R}_{12345} = -48\left[\left(\lambda_1+\lambda_2\right)\sfX_{12}^2-\frac{1}{2}\,\sfX_{12}^3\right],\qquad
 \int_\inn\cAb^{12}_{ab}\,\bA^{1345}_{ab}=-16\,\lambda_1\,\sfX_{13}^2\,,
\end{align}
which lead, upon using eqs.~\eqref{eq:I5} and \eqref{eq:basic}, to the finite-$\Nc$ coefficients of parts B and C of table~\ref{tab:S5}:
\begin{subequations}\label{eq:b5BC}
\begin{align}
 b_5^{\rm B} &= 12\,\big\langle\lambda_1\,\sfX^2\big\rangle-3\,\big\langle\sfX^3\big\rangle=3\,\zeta_2\zeta_3\,,\\
 b_5^{\rm C} &= 2\,\big\langle\lambda_1\,\sfX^2\big\rangle=3\,\zeta_5-\zeta_2\zeta_3\,.
\end{align}
\end{subequations}

At six loops there are three parts of this type: B, C and D. For the latter two, eqs.~\eqref{eq:N6parts}, \eqref{eq:G5_in} and \eqref{eq:Ain} immediately yield
\begin{align}\label{eq:N6CD_in}
 \int_\inn\cN^{\rm C} = 96\,\lambda_1\left[\left(\lambda_1+\lambda_3\right)\sfX_{13}^2-\frac{1}{2}\,\sfX_{13}^3\right],\qquad\qquad
 \int_\inn\cN^{\rm D} = 32\,\lambda_1^2\,\sfX_{14}^2\,,
\end{align}
while for part B we obtain from the explicit expression of $\cN^{\R\R\V\V\V\R}_{123456}$:
\begin{align}\label{eq:N6B_in}
 \int_\inn\cN^{\rm B} = 192\left(\lambda_1+\lambda_2\right)^2\sfX_{12}^2-192\left(\lambda_1+\lambda_2\right)\sfX_{12}^3+56\,\sfX_{12}^4\,.
\end{align}
Thus, with $b_6^{\rm P}=\frac{1}{16}\langle\int_\inn\cN^{\rm P}\rangle$ (eqs.~\eqref{eq:I6} and \eqref{eq:S6P}) and eqs.~\eqref{eq:basic}, we have
\begin{subequations}\label{eq:b6BCD}
\begin{align}
 b_6^{\rm B} &= 24\,\big\langle\lambda_1^2\,\sfX^2\big\rangle+24\,\big\langle\lambda_1\lambda_2\,\sfX^2\big\rangle-24\,\big\langle\lambda_1\,\sfX^3\big\rangle+\frac{7}{2}\,\big\langle\sfX^4\big\rangle=\frac{83}{4}\,\zeta_6+9\,\zeta_3^2\,,\\
 b_6^{\rm C} &= 6\,\big\langle\lambda_1^2\,\sfX^2\big\rangle+6\,\big\langle\lambda_1\lambda_3\,\sfX^2\big\rangle-3\,\big\langle\lambda_1\,\sfX^3\big\rangle=\frac{21}{8}\,\zeta_6+\frac{9}{2}\,\zeta_3^2\,,\\
 b_6^{\rm D} &= 2\,\big\langle\lambda_1^2\,\sfX^2\big\rangle=\frac{89}{24}\,\zeta_6-\zeta_3^2\,.
\end{align}
\end{subequations}
Numerically, $b_6^{\rm B}\simeq34.1143$, $b_6^{\rm C}\simeq9.1728$ and $b_6^{\rm D}\simeq2.3277$. We have verified all of the above closed forms by direct numerical integration (to more than ten significant digits). They are also in agreement with the Monte Carlo results reported in tables~\ref{tab:S5} and \ref{tab:S6}.

\subsection{Second-order finite-\texorpdfstring{$N_c$}{Nc} contributions at six loops}

The second-order finite-$\Nc$ functions $\cM$ contribute to parts B, F and G (eq.~\eqref{eq:M6parts}). In all three parts gluons $k_5$ and $k_6$ are inside the measured hemisphere. Since each term of the function $\cM^{\R\R\V\V\V\R}_{123456}$, eqs.~\eqref{eq:M6} and \eqref{eq:H6}, contains at least one of the factors $\Delta_5$ or $\Delta_6$, it follows from eq.~\eqref{eq:TUD_in} that its integral over the directions of the said two gluons vanishes. Therefore
\begin{align}\label{eq:c6B}
 c_6^{\rm B}=0\,,
\end{align}
and only the functions $\cM^{\R\R\R\V\V\R}_{123456}$ and $\cM^{\R\R\V\R\V\R}_{123456}$ contribute to parts F and G, respectively. Integrating the latter functions over the directions of the three gluons inside the measured hemisphere we find that, although they are fairly lengthy, their integrals collapse to single terms:
\begin{subequations}\label{eq:M6_in}
\begin{align}
 \int_\inn\cM^{\R\R\R\V\V\R}_{123456} &= 12\;w^1_{ab}\,w^2_{ab}\,w^3_{ab}\;\sfX_{12}\,\sfX_{13}\,\sfX_{23}\,,\\
 \int_\inn\cM^{\R\R\V\R\V\R}_{123456} &= \;4\;w^1_{ab}\,w^2_{ab}\,w^4_{ab}\;\sfX_{12}\,\sfX_{14}\,\sfX_{24}\,.
\end{align}
\end{subequations}
The integral of the product of three functions $\sfX$ over the directions of the three gluons outside the measured hemisphere is readily computed with the aid of eq.~\eqref{eq:Fourier}. The azimuthal averaging only retains the terms for which the three Fourier modes are equal, and we have
\begin{align}\label{eq:XXX}
 \int\prod_{i=1}^3\d\eta_i\,\frac{\d\phi_i}{2\pi}\;\Theta(-\eta_i)\;\sfX_{12}\,\sfX_{13}\,\sfX_{23} = 2\sum_{n=1}^\infty\frac{1}{n^3}\left(\frac{1}{2n}\right)^3=\frac{\zeta_6}{4}\,.
\end{align}
Consequently, with $c_6^{\rm P}=\frac{1}{8}\langle\int_\inn\cM^{\rm P}\rangle$ and $w^i_{ab}=2$,
\begin{align}\label{eq:c6FG}
 c_6^{\rm F} = 3\,\zeta_6\,,\qquad\qquad c_6^{\rm G}=\zeta_6\,,
\end{align}
and hence
\begin{align}\label{eq:c6FG-b}
	 \gamma_6\,\zeta_6=c_6^{\rm F}+c_6^{\rm G}=4\,\zeta_6\,.
\end{align}
This is the result quoted in eq.~\eqref{eq:abc6}. It is worth noting that the first finite-$\Nc$ correction at four loops and the second-order one at six loops are thus both given by integrals of products of the single function $\sfX_{ij}$, namely, $\langle\sfX_{12}^2\rangle$ for the former and eq.~\eqref{eq:XXX} for the latter.

\section{A note on the zeta values}
\label{app:Zeta}

It was noticed in appendix B of ref.~\cite{Khelifa-Kerfa:2015mma} that the two- and three-loop NGLs coefficients are related to a logarithmic-integral representation of the Riemann zeta function, and the question was raised as to whether a deeper relation exists. The results of the present paper shed some light on this question.

\subsection{One gluon outside the measured hemisphere}

The integral in eq.~\eqref{eq:SmA} is nothing but the said representation,
\begin{align}\label{eq:zeta_log}
 \zeta_n = \frac{2}{(n-1)!}\int_{-\infty}^0\d\eta\,\left[-\ln\left(1-e^{2\eta}\right)\right]^{n-1}\,,\qquad n\geq2\,.
\end{align}
According to eq.~\eqref{eq:SmA}, the part with a single gluon outside $\mathcal{H}_R$ therefore contributes $(n-1)!\,\zeta_n$ to the coefficient $\cS_n$ of eq.~\eqref{eq:SNG_Sn} at every loop order,
\begin{align}\label{eq:Sn_A}
 \cS_n = (n-1)!\,\zeta_n+\left(\text{parts with two or more gluons outside }\mathcal{H}_R\right).
\end{align}
At three loops, for instance, the first term equals $2\,\zeta_3$ and the part with two gluons outside $\mathcal{H}_R$ contributes $-\zeta_3$. Substituting the first term of eq.~\eqref{eq:Sn_A} into eq.~\eqref{eq:SNG_Sn}, and recalling the Taylor expansion $\ln\Gamma(1+x)=-\gamma_E\,x+\sum_{n\geq2}\zeta_n\,(-x)^n/n$, which is valid for $|x|<1$, the contribution of this part to the exponent of the NGLs factor sums to
\begin{align}\label{eq:Gamma}
 \ln\S^\NG\Big|_{\rm A} = -\frac{\CF}{\CA}\Big[\ln\Gamma\left(1+\CA\Lb\right)+\gamma_E\,\CA\Lb\Big]\,,
\end{align}
where $\gamma_E$ is the Euler--Mascheroni constant. This expression coincides with the one-dressed-gluon approximation of ref.~\cite{Larkoski:2015zka} (eq.~(4.14) therein), with the logarithm $\ln(m_L/m_R)$ of that reference in place of $L$. The zeta values $\zeta_n$ that appear in the NGLs coefficients thus originate, in the simplest part, from the expansion of the logarithm of the Gamma function. Eq.~\eqref{eq:Gamma} is analytic for $\CA\Lb>-1$ and has a logarithmic singularity at $\CA\Lb=-1$, where the Gamma function has its first pole. The series of part A alone therefore has a radius of convergence $|\CA\Lb|=1$, and the singularity that limits it is located precisely where ref.~\cite{Larkoski:2016zzc} finds the singularity that limits the convergence of the fixed-order expansion (see section~\ref{sec:Comparison_AllOrders}).

\subsection{Several gluons outside the measured hemisphere}

When two or more gluons are outside $\mathcal{H}_R$, the integrations over the gluons inside it produce, in addition to $\lambda_i$, the function $\sfX_{ij}$ of eq.~\eqref{eq:sfX}, and the Fourier expansions \eqref{eq:Fourier} turn the remaining integrals into Euler sums (eqs.~\eqref{eq:basic}). All the coefficients that we have obtained analytically in this way, as well as the large-$\Nc$ coefficients \eqref{eq:alpha56}, are of uniform weight: only $\zeta_5$ and $\zeta_2\zeta_3$ appear at five loops, and only $\zeta_6$ and $\zeta_3^2$ at six loops (recall that $\zeta_2\zeta_4$ and $\zeta_2^3$ are rational multiples of $\zeta_6$).

A particularly simple family of integrals is that of the closed chains of the function $\sfX_{ij}$. For $n\geq2$ gluons outside $\mathcal{H}_R$ one finds, from eq.~\eqref{eq:Fourier},
\begin{align}\label{eq:cycle}
 \int\prod_{i=1}^n\d\eta_i\,\frac{\d\phi_i}{2\pi}\;\Theta(-\eta_i)\;\;\sfX_{12}\,\sfX_{23}\cdots\sfX_{n-1,n}\,\sfX_{n1} = \frac{\zeta_{2n}}{2^{n-1}}\,.
\end{align}
Indeed, the azimuthal integrations only retain the terms in which all the Fourier modes are equal, for which the average of the product of the $n$ cosines is $2^{1-n}$, and each rapidity integration yields a factor $1/2m$ for the mode $m$. The cases $n=2$ and $n=3$ of eq.~\eqref{eq:cycle} are the first of eqs.~\eqref{eq:basic} and eq.~\eqref{eq:XXX}, respectively. Closed chains thus only yield even zeta values, i.e., rational multiples of $\pi^{2n}$. This explains why the coefficients of the new colour structures at four and six loops are simply $\zeta_4$ and $4\,\zeta_6$, with no $\zeta_3^2$ term in the latter. As found in appendix~\ref{app:AngInt}, they are entirely given by such chains, namely $\sfX_{12}^2$ at four loops and $\sfX_{12}\,\sfX_{13}\,\sfX_{23}$ at six loops.

\section{Large-\texorpdfstring{$N_c$}{Nc} integrands at six loops}
\label{app:LargeNc6}

We list in this appendix the large-$\Nc$ integrands $\mathcal{L}^{\rm P}$ of the sixteen parts of the irreducible six-loop contribution, eqs.~\eqref{eq:S6_FiniteSplitting} and \eqref{eq:I6}. They are obtained from the bracket of eq.~\eqref{eq:W6tilde} by setting to zero, for each real/virtual configuration of part P, the (pseudo-)antennae for which virtual gluons are emitters, multiplying by $(-1)$ for each virtual gluon, and summing over the configurations of the part. Only the terms in which all gluons inside $\mathcal{H}_R$ are non-emitters and every gluon outside it (as indicated in table~\ref{tab:S6}) is an emitter survive, with an overall sign $(-1)^{n_\inn-1}$, where $n_\inn$ is the number of gluons inside $\mathcal{H}_R$. We have:
\begin{subequations}\label{eq:L6parts}
\begin{align}
 \mathcal{L}^{\rm A} &= \cA^{12}_{ab} \cAb^{13}_{ab} \cAb^{14}_{ab} \cAb^{15}_{ab} \cAb^{16}_{ab},\\
 \mathcal{L}^{\rm B} &= -\Big[\cA^{13}_{ab} \cAb^{14}_{ab} \cAb^{15}_{ab} \cBb^{126}_{ab}+\cA^{13}_{ab} \cAb^{14}_{ab} \cAb^{16}_{ab} \cBb^{125}_{ab}+\cA^{13}_{ab} \cAb^{14}_{ab} \fAb^{1256}_{ab}\,+\notag\\
 &\qquad+\cA^{13}_{ab} \cAb^{15}_{ab} \cAb^{16}_{ab} \cBb^{124}_{ab}+\cA^{13}_{ab} \cAb^{15}_{ab} \fAb^{1246}_{ab}+\cA^{13}_{ab} \cAb^{16}_{ab} \fAb^{1245}_{ab}\,+\notag\\
 &\qquad+\cA^{13}_{ab} \bbAb^{12456}_{ab}+\cA^{14}_{ab} \cAb^{15}_{ab} \cAb^{16}_{ab} \cBb^{123}_{ab}+\cA^{14}_{ab} \cAb^{15}_{ab} \fAb^{1236}_{ab}\,+\notag\\
 &\qquad+\cA^{14}_{ab} \cAb^{16}_{ab} \fAb^{1235}_{ab}+\cA^{14}_{ab} \bbAb^{12356}_{ab}+\cA^{15}_{ab} \cAb^{16}_{ab} \fAb^{1234}_{ab}+\cA^{15}_{ab} \bbAb^{12346}_{ab}\,+\notag\\
 &\qquad+\cA^{16}_{ab} \bbAb^{12345}_{ab}+\sE^{123456}_{ab}\Big],\\
 \mathcal{L}^{\rm C} &= -\Big[\cA^{12}_{ab} \cAb^{14}_{ab} \cAb^{15}_{ab} \cBb^{136}_{ab}+\cA^{12}_{ab} \cAb^{14}_{ab} \cAb^{16}_{ab} \cBb^{135}_{ab}+\cA^{12}_{ab} \cAb^{14}_{ab} \fAb^{1356}_{ab}\,+\notag\\
 &\qquad+\cA^{12}_{ab} \cAb^{15}_{ab} \cAb^{16}_{ab} \cBb^{134}_{ab}+\cA^{12}_{ab} \cAb^{15}_{ab} \fAb^{1346}_{ab}+\cA^{12}_{ab} \cAb^{16}_{ab} \fAb^{1345}_{ab}\,+\notag\\
 &\qquad+\cA^{12}_{ab} \bbAb^{13456}_{ab}\Big],\\
 \mathcal{L}^{\rm D} &= -\Big[\cA^{12}_{ab} \cAb^{13}_{ab} \cAb^{15}_{ab} \cBb^{146}_{ab}+\cA^{12}_{ab} \cAb^{13}_{ab} \cAb^{16}_{ab} \cBb^{145}_{ab}+\cA^{12}_{ab} \cAb^{13}_{ab} \fAb^{1456}_{ab}\Big],\\
 \mathcal{L}^{\rm E} &= -\cA^{12}_{ab} \cAb^{13}_{ab} \cAb^{14}_{ab} \cBb^{156}_{ab},\\
 \mathcal{L}^{\rm F} &= \Big[\cA^{14}_{ab} \cBb^{125}_{ab} \cBb^{136}_{ab}+\cA^{14}_{ab} \cBb^{126}_{ab} \cBb^{135}_{ab}+\cA^{15}_{ab} \cBb^{124}_{ab} \cBb^{136}_{ab}+\cB^{136}_{ab} \fAb^{1245}_{ab}\,+\notag\\
 &\qquad+\cA^{16}_{ab} \cBb^{124}_{ab} \cBb^{135}_{ab}+\cB^{135}_{ab} \fAb^{1246}_{ab}+\cB^{124}_{ab} \fAb^{1356}_{ab}+\cA^{15}_{ab} \cBb^{126}_{ab} \cBb^{134}_{ab}\,+\notag\\
 &\qquad+\cA^{16}_{ab} \cBb^{125}_{ab} \cBb^{134}_{ab}+\cB^{134}_{ab} \fAb^{1256}_{ab}+\cB^{125}_{ab} \fAb^{1346}_{ab}+\cB^{126}_{ab} \fAb^{1345}_{ab}\,+\notag\\
 &\qquad+\cA^{14}_{ab} \cAb^{15}_{ab} \cCb^{1236}_{ab}+\cA^{14}_{ab} \fAtb^{12536}_{ab}+\cA^{14}_{ab} \cAb^{16}_{ab} \cCb^{1235}_{ab}+\cA^{14}_{ab} \fAtb^{12635}_{ab}\,+\notag\\
 &\qquad+\cA^{14}_{ab} \fBb^{12356}_{ab}+\cA^{15}_{ab} \fAtb^{12436}_{ab}+\wt{\sC}^{124536}_{ab}+\cA^{16}_{ab} \fAtb^{12435}_{ab}+\wt{\sC}^{124635}_{ab}+\wt{\sB}^{124356}_{ab}\,+\notag\\
 &\qquad+\cA^{15}_{ab} \cAb^{16}_{ab} \cCb^{1234}_{ab}+\cA^{15}_{ab} \fAtb^{12634}_{ab}+\cA^{15}_{ab} \fBb^{12346}_{ab}+\cA^{16}_{ab} \fAtb^{12534}_{ab}+\wt{\sC}^{125634}_{ab}\,+\notag\\
 &\qquad+\wt{\sB}^{125346}_{ab}+\cA^{16}_{ab} \fBb^{12345}_{ab}+\wt{\sB}^{126345}_{ab}+\sD^{123456}_{ab}\Big],\\
 \mathcal{L}^{\rm G} &= \Big[\cA^{13}_{ab} \cBb^{125}_{ab} \cBb^{146}_{ab}+\cA^{13}_{ab} \cBb^{126}_{ab} \cBb^{145}_{ab}+\cA^{13}_{ab} \cAb^{15}_{ab} \cCb^{1246}_{ab}+\cA^{13}_{ab} \fAtb^{12546}_{ab}\,+\notag\\
 &\qquad+\cA^{13}_{ab} \cAb^{16}_{ab} \cCb^{1245}_{ab}+\cA^{13}_{ab} \fAtb^{12645}_{ab}+\cA^{13}_{ab} \fBb^{12456}_{ab}+\cA^{15}_{ab} \cBb^{123}_{ab} \cBb^{146}_{ab}\,+\notag\\
 &\qquad+\cB^{146}_{ab} \fAb^{1235}_{ab}+\cA^{16}_{ab} \cBb^{123}_{ab} \cBb^{145}_{ab}+\cB^{145}_{ab} \fAb^{1236}_{ab}+\cB^{123}_{ab} \fAb^{1456}_{ab}\,+\notag\\
 &\qquad+\cA^{15}_{ab} \fAtb^{12346}_{ab}+\wt{\sC}^{123546}_{ab}+\cA^{16}_{ab} \fAtb^{12345}_{ab}+\wt{\sC}^{123645}_{ab}+\wt{\sB}^{123456}_{ab}\Big],\\
 \mathcal{L}^{\rm H} &= \Big[\cA^{13}_{ab} \cAb^{14}_{ab} \cCb^{1256}_{ab}+\cA^{13}_{ab} \cBb^{124}_{ab} \cBb^{156}_{ab}+\cA^{13}_{ab} \fAtb^{12456}_{ab}+\cA^{14}_{ab} \cBb^{123}_{ab} \cBb^{156}_{ab}\,+\notag\\
 &\qquad+\cA^{14}_{ab} \fAtb^{12356}_{ab}+\cB^{156}_{ab} \fAb^{1234}_{ab}+\wt{\sC}^{123456}_{ab}\Big],\\
 \mathcal{L}^{\rm I} &= \Big[\cA^{12}_{ab} \cBb^{135}_{ab} \cBb^{146}_{ab}+\cA^{12}_{ab} \cBb^{136}_{ab} \cBb^{145}_{ab}+\cA^{12}_{ab} \cAb^{15}_{ab} \cCb^{1346}_{ab}+\cA^{12}_{ab} \fAtb^{13546}_{ab}\,+\notag\\
 &\qquad+\cA^{12}_{ab} \cAb^{16}_{ab} \cCb^{1345}_{ab}+\cA^{12}_{ab} \fAtb^{13645}_{ab}+\cA^{12}_{ab} \fBb^{13456}_{ab}\Big],\\
 \mathcal{L}^{\rm J} &= \Big[\cA^{12}_{ab} \cAb^{14}_{ab} \cCb^{1356}_{ab}+\cA^{12}_{ab} \cBb^{134}_{ab} \cBb^{156}_{ab}+\cA^{12}_{ab} \fAtb^{13456}_{ab}\Big],\\
 \mathcal{L}^{\rm K} &= \cA^{12}_{ab} \cAb^{13}_{ab} \cCb^{1456}_{ab},\\
 \mathcal{L}^{\rm L} &= -\Big[\cB^{135}_{ab} \cCb^{1246}_{ab}+\cB^{136}_{ab} \cCb^{1245}_{ab}+\cB^{125}_{ab} \cCb^{1346}_{ab}+\cB^{126}_{ab} \cCb^{1345}_{ab}+\cB^{146}_{ab} \cCb^{1235}_{ab}\,+\notag\\
 &\qquad+\cB^{145}_{ab} \cCb^{1236}_{ab}+\wt{\sD}^{123546}_{ab}+\wt{\sD}^{123645}_{ab}+\cA^{15}_{ab} \cDb^{12346}_{ab}+\wt{\sA}^{125346}_{ab}+\sC^{123546}_{ab}\,+\notag\\
 &\qquad+\cA^{16}_{ab} \cDb^{12345}_{ab}+\wt{\sA}^{126345}_{ab}+\sC^{123645}_{ab}+\sB^{123456}_{ab}\Big],\\
 \mathcal{L}^{\rm M} &= -\Big[\cB^{124}_{ab} \cCb^{1356}_{ab}+\cB^{134}_{ab} \cCb^{1256}_{ab}+\cA^{14}_{ab} \cDb^{12356}_{ab}+\wt{\sA}^{124356}_{ab}+\cB^{156}_{ab} \cCb^{1234}_{ab}\,+\notag\\
 &\qquad+\wt{\sD}^{123456}_{ab}+\sC^{123456}_{ab}\Big],\\
 \mathcal{L}^{\rm N} &= -\Big[\cA^{13}_{ab} \cDb^{12456}_{ab}+\cB^{123}_{ab} \cCb^{1456}_{ab}+\wt{\sA}^{123456}_{ab}\Big],\\
 \mathcal{L}^{\rm O} &= -\cA^{12}_{ab} \cDb^{13456}_{ab},\\
 \mathcal{L}^{\rm P} &= \sA^{123456}_{ab}.
\end{align}
\end{subequations}
The corresponding five-loop integrands are given in eqs.~\eqref{eq:I5}. All of the above integrands, as well as the finite-$\Nc$ ones, are provided in the notebook \texttt{EikAmpSq\_6loops.nb}.

\bibliographystyle{JHEP}
\bibliography{refs}

\end{document}